\documentclass[12pt, onecolumn]{article}

\usepackage[dvipdfmx]{graphicx}
\usepackage[utf8]{inputenc}
\usepackage[T1]{fontenc}
\usepackage{amsmath,amsthm,amssymb,mathtools}
\usepackage{xcolor}
\usepackage{tikz}
\usetikzlibrary{calc,arrows.meta,positioning,shapes.geometric}
\usepackage{enumitem}
\usepackage[section]{placeins}
\usepackage[margin=25truemm]{geometry}
\usepackage[hidelinks]{hyperref}
\mathtoolsset{showonlyrefs=true}
\numberwithin{equation}{section}

\newtheorem{proposition}{Proposition}[section]
\newtheorem{lemma}[proposition]{Lemma}
\newtheorem{theorem}[proposition]{Theorem}
\theoremstyle{definition}
\newtheorem{definition}[proposition]{Definition}
\newtheorem{example}[proposition]{Example}

\definecolor{accent}{HTML}{183B47}
\definecolor{blueedge}{HTML}{23597A}
\definecolor{rededge}{HTML}{A23B2D}
\definecolor{quiet}{HTML}{4F6068}

\newcommand{\PSP}{\mathsf{PSPACE}}
\newcommand{\CC}{\mathcal{C}}
\newcommand{\Eblue}{E_{\mathrm{B}}}
\newcommand{\Ered}{E_{\mathrm{R}}}
\newcommand{\Eint}[1]{E_{#1,\mathrm{int}}}
\newcommand{\Ecl}[1]{E_{#1,\mathrm{cl}}}
\newcommand{\Eclground}{E_{\mathrm{cl}}^g}
\newcommand{\BRH}{\textnormal{\textsc{BR-Hackenbush}}}
\newcommand{\vlow}{\underline{v}}
\newcommand{\edgecount}[1]{\lvert E(#1)\rvert}
\newcommand{\made}{X_{\mathrm{Maker}}}
\newcommand{\blocked}{X_{\mathrm{Breaker}}}
\newcommand{\unclaimed}{X_{\mathrm{free}}}

\newlist{proofcases}{enumerate}{2}
\setlist[proofcases,1]{wide=0pt,label=\emph{Case~\arabic*.},ref=\arabic*}
\setlist[proofcases,2]{wide=0pt,leftmargin=1.2em,label=\emph{Case~\theproofcasesi\alph*.},ref=\theproofcasesi\alph*}

\newcommand{\eqlab}[2]{\overset{(\mathrm{#1})}{#2}}

\tikzset{
  every node/.append style={text=black},
  every label/.append style={text=black},
  bodyedge/.style={draw=blueedge,line width=1.1pt,line cap=round},
  redbranch/.style={draw=rededge,line width=1.5pt,densely dashed,line cap=round},
  dotv/.style={circle,fill=accent,inner sep=0pt,minimum size=4.4pt},
  gdotv/.style={circle,fill=accent,draw=blueedge,double,double distance=1.3pt,line width=0.8pt,inner sep=0pt,minimum size=4.8pt},
  midv/.style={rectangle,draw=accent,fill=white,inner sep=0pt,minimum size=4.2pt,line width=0.7pt},
  gmidv/.style={rectangle,draw=blueedge,fill=white,double,double distance=1.2pt,line width=0.75pt,inner sep=0pt,minimum size=4.6pt},
  headv/.style={circle,draw=accent,fill=white,inner sep=0pt,minimum size=6pt,line width=1pt},
  lab/.style={font=\small,inner sep=1.5pt},
  cutedge/.style={draw=quiet!70,densely dotted,line width=0.9pt},
  moveguide/.style={-{Stealth[length=4.5pt]},draw=quiet,line width=0.7pt},
  figtitle/.style={font=\small\bfseries,align=center,inner sep=2pt},
  notedegree/.style={circle,draw=accent,fill=white,inner sep=0.6pt,minimum size=13pt,font=\small},
  pairstroke/.style={draw=blueedge,line width=2.4pt,line cap=round}
}

\tikzset{
  profileother/.style={draw=blueedge,densely dashed,line width=.8pt,line cap=round},
  profileconditional/.style={draw=blueedge,dash pattern=on 3pt off 1.25pt on .6pt off 1.25pt,line width=.85pt},
  profileground/.style={diamond,draw=black,fill=black,inner sep=0pt,minimum size=3.7pt},
  profileoutside/.style={circle,draw=blueedge,densely dashed,fill=white,inner sep=0pt,minimum size=6pt,line width=.7pt}
}
\newcommand{\profilegraph}[5]{%
 \coordinate (pa) at (0,0); \coordinate (pb) at (2,0);
 \coordinate (pc) at (3.2,0); \coordinate (pd) at (5.2,0);
 \coordinate (pu) at (1,1.28); \coordinate (pv) at (4.2,1.28);
 \coordinate (ps) at (2.6,-1.25);
 \foreach \p/\q/\selected/\angle in
   {pa/pb/1/90,pb/pc/1/90,pc/pd/1/90,
    pa/pu/#2/154,pb/pu/#2/26,pc/pv/#3/154,pd/pv/#3/26,
    pa/ps/#1/240,pd/ps/#1/300}{
   \coordinate (pw) at ($(\p)!.5!(\q)$);
   \draw[profileother] (pw)--++(\angle:.48) node[profileground] {};
   \draw[bodyedge] (\p)--(pw);
   \ifnum\selected=1
     \draw[bodyedge] (pw)--(\q);
   \else
     \draw[profileother] (pw)--(\q);
   \fi
   \node[midv] at (pw) {};
 }
 \ifnum#5=1
   \foreach \p in {pu,pv}
     \draw[profileother] (\p)--++(0,.60) node[profileground] {};
 \fi
 \ifnum#5=2
   \draw[profileconditional] (pu)--++(0,.60) node[profileground] {};
 \fi
 \foreach \p in {pa,pb,pc,pd}\node[dotv] at (\p) {};
 \foreach \p/\selected in {ps/#1,pu/#2,pv/#3}{
   \ifnum\selected=1 \node[headv] at (\p) {};
   \else \node[profileoutside] at (\p) {};
   \fi
 }
 \node[lab,anchor=north] at ($(ps)+(0,-.10)$) {$s_{#4}$};
 \node[lab,anchor=east] at ($(pu)+(-.14,.16)$) {$u_{#4,1}$};
 \node[lab,anchor=west] at ($(pv)+(.14,.16)$) {$u_{#4,2}$};
}

\title{Blue--Red Hackenbush is $\PSP$-complete}
\author{Kengo Hashimoto}
\date{}

\begin{document}
\maketitle

\begin{abstract}
Blue--Red Hackenbush is a fundamental ruleset in combinatorial game theory, played on a finite undirected graph with blue and red edges.
Berlekamp, Conway, and Guy showed that determining whether Left has a first-player winning strategy from a given position under normal play is $\mathsf{NP}$-hard.
Whether this problem is $\mathsf{PSPACE}$-hard has long been an open question.
This paper resolves the question by proving $\mathsf{PSPACE}$-completeness via a polynomial-time reduction from the Maker--Breaker game.
\end{abstract}

%%%%%%%%%%%%%%%%%%%%%%%%%%%%%
\section{Introduction}
%%%%%%%%%%%%%%%%%%%%%%%%%%%%%
\label{sec:intro}

\textsc{Blue--Red Hackenbush} (\BRH{}) is a ruleset for a two-player combinatorial game. 
A position in \BRH{} is a finite undirected graph with a distinguished vertex $g$ representing the ground.
Each edge is colored either blue or red, and every vertex is reachable from the ground $g$.
Two players, Left and Right, move alternately:
Left chooses and cuts one blue edge, and Right chooses and cuts one red edge.
Immediately after each cut, only the connected component containing the ground $g$ is retained, and all components disconnected from the ground are removed.
Under normal play, a player who has no available edge to cut on their turn loses.

In \textit{Winning Ways}~\cite{ww}, Berlekamp, Conway, and Guy showed that computing the game value of a given \BRH{} position is $\mathsf{NP}$-hard via a reduction from the Steiner tree problem.
Deciding whether Left has a winning strategy as the first player is likewise $\mathsf{NP}$-hard.
However, whether normal-play \BRH{} is $\PSP$-hard has long been an open problem in combinatorial game theory~\cite[Sec.~6]{fenner2015}.

Stewart~\cite{stewart2012} showed that one can determine in polynomial time whether Left has a winning strategy in mis\`ere-play \BRH{}.
For the multiplayer variant on strings, Cincotti~\cite{cincotti2009} proved that deciding whether a given coalition can force one of its members to win is $\PSP$-complete when the number of players is part of the input.

In this paper, we settle the above open problem by proving the following theorem.

\begin{theorem}
\label{thm:main}
In normal-play \BRH{}, deciding whether Left has a winning strategy as the first player is $\PSP$-complete,
where the input explicitly lists the vertices and the colored edges and designates the ground vertex $g$.
\end{theorem}

Membership in $\PSP$ follows immediately.
The length of every play is bounded above by the number of edges,
so one can determine which player has a winning strategy by traversing the game tree in polynomial space.

The remainder of this paper is devoted to proving $\PSP$-hardness.
Section~\ref{sec:values} introduces basic notation and definitions, formalizes \BRH{} positions and moves, and derives a lower bound on the game value for the positions used in the reduction.
Section~\ref{sec:construction} constructs a \BRH{} position in polynomial time from a given Maker--Breaker instance.
Section~\ref{sec:maker} shows that if Maker has a winning strategy, then Left wins moving first in the constructed position.
Section~\ref{sec:breaker} shows that if Breaker has a winning strategy, then Right wins moving second.

%%%%%%%%%%%%%%%%%%%%%%%%%%%%%
\section{Preliminaries}
\label{sec:values}
%%%%%%%%%%%%%%%%%%%%%%%%%%%%%

\subsection{\BRH{} Positions}

For a nonnegative integer $k$, we write $[k] \coloneqq \{1, \dots, k\}$, where $[0] \coloneqq \emptyset$.
For a finite undirected graph $G$, let $V(G)$ and $E(G)$ denote its vertex set and edge set, respectively.
For $z \in V(G)$, let $\deg_G(z)$ denote the degree of $z$ in $G$; for $U \subseteq V(G)$, let $G[U]$ denote the subgraph of $G$ induced by $U$; for $e \in E(G)$, let $G - e \coloneqq (V(G), E(G) \setminus \{e\})$; and for $F \subseteq E(G)$, let $G - F \coloneqq (V(G), E(G) \setminus F)$.
In a simple graph, let $pq$ denote an edge between vertices $p$ and $q$.

Formally, a \emph{\BRH{} position} is a $4$-tuple
\begin{align}
  G = \bigl(V(G),\, \Eblue(G),\, \Ered(G),\, g\bigr),
\end{align}
where $g \in V(G)$ is a distinguished vertex called the \emph{ground}, the sets $\Eblue(G)$ and $\Ered(G)$ are disjoint finite sets of \emph{blue} and \emph{red} edges, respectively, and the underlying undirected graph $(V(G), E(G))$ with $E(G) \coloneqq \Eblue(G) \sqcup \Ered(G)$ is connected.
In general \textsc{Hackenbush}, parallel edges and loops are allowed, though every position constructed in our reduction is a simple graph.

Given a position $G$ and an edge $e \in E(G)$,
we define the position obtained from $G$ by \emph{cutting} $e$ as
\begin{align}
  G^e \coloneqq \bigl(V',\, E' \cap \Eblue(G),\, E' \cap \Ered(G),\, g\bigr),
\end{align}
where $(V', E')$ is the connected component of $(V(G), E(G) \setminus \{e\})$ containing $g$.
Unlike edge deletion $G - e$ in an undirected graph, the cut $G^e$ retains only the connected component containing the ground $g$.
A \emph{Left option} (resp.~Right option) of $G$ is a position $G^e$ with $e \in \Eblue(G)$ (resp.~$e \in \Ered(G)$).
We say that a position $G'$ is a \emph{subposition} of $G$ if $G'$ is obtained from $G$ by a finite, possibly empty, sequence of edge cuts, not necessarily alternating between blue and red edges.

Let $v(G)$ denote the game value of a position $G$.
For background on game values, their ordering, and disjunctive sums, see \cite{ww, conway2001, siegel2013, sjostrand}.
Every \BRH{} position has a dyadic rational value~\cite[Theorem~7.2]{sjostrand}.
Therefore, in normal-play \BRH{}, Left wins moving first if and only if $v(G) > 0$, and wins moving second if and only if $v(G) \ge 0$.
Also, cutting a blue edge strictly decreases the value, and cutting a red edge strictly increases it~\cite[Lemma~7.1]{sjostrand}. Namely,
\begin{equation}
  v(G^e) < v(G) \,\,\text{for any}\,\, e\in\Eblue(G), \qquad
  v(G) < v(G^f) \,\,\text{for any}\,\, f\in\Ered(G).
  \label{eq:monotone}
\end{equation}

\subsection{Body-and-Branch Positions}
\label{sec:body-and-branch}

\begin{figure}[!htbp]
\centering
\begin{tikzpicture}[x=1cm,y=0.9cm]
 \foreach \shiftx/\rootvertex/\panel in {0/z/G,5.6/g/{\widehat{G}}}{
   \begin{scope}[xshift=\shiftx cm]
     \coordinate (g) at (0,0);
     \coordinate (z) at (0,1);
     \coordinate (u) at (-1.05,1.65);
     \coordinate (r) at (1.05,1.40);
     \coordinate (t) at (1.05,2.22);
     \draw[bodyedge] (g)--(z);
     \draw[redbranch] (z)--(u);
     \draw[redbranch] (\rootvertex)--(r);
     \draw[bodyedge] (r)--(t);
     \foreach \vertex/\side in {g/below,z/above,u/left,r/right,t/above}
       \node[dotv,label={[font=\small,label distance=1pt]\side:$\vertex$}] at (\vertex) {};
     \node[lab] at (0,-0.82) {Position $\panel$};
   \end{scope}
 }
\end{tikzpicture}
\caption{Solid lines represent blue edges and dashed lines represent red edges.
In $G$ on the left, the body is $gz$, the edge $zu$ is a mark on vertex $z$, and the edges $zr$ and $rt$ form a red--blue stalk. In $\widehat{G}$ on the right, the base of the red--blue stalk has been moved from $z$ to the ground $g$.}
\label{fig:branches}
\end{figure}
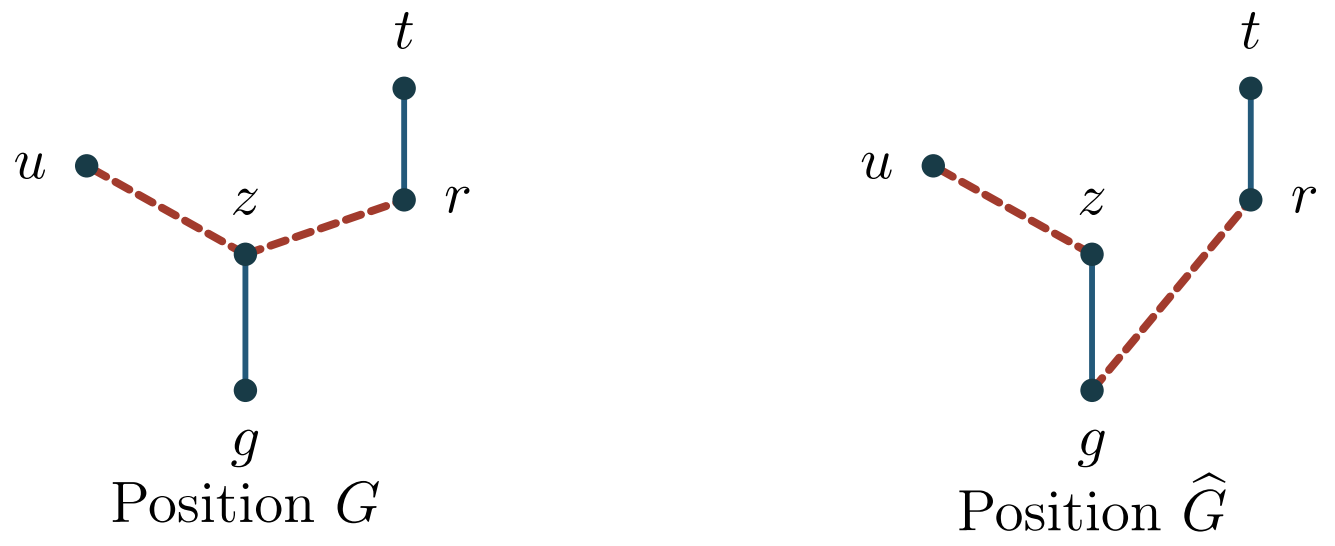

We next formalize the restricted class of positions used throughout the paper.
We call a \BRH{} position $G = (V(G), \Eblue(G), \Ered(G), g)$ a \emph{body-and-branch position} if it decomposes into
\begin{itemize}
  \item a connected subgraph $H = (V(H), E(H))$ with $g \in V(H)$ and $E(H) \subseteq \Eblue(G)$, called the \emph{body} of $G$;
  \item a finite collection $\mathcal{M}(G)$ of \emph{marks}, each represented by a pair $(z, r)$ with $z \in V(H)$ and $r \in V(G) \setminus V(H)$, contributing a red edge $zr \in \Ered(G)$, called a \emph{mark on $z$};
  \item and a finite collection $\mathcal{S}(G)$ of \emph{red--blue stalks} (or simply \emph{stalks}), each represented by a triple $(z, r, t)$ with $z \in V(H)$ and distinct $r, t \in V(G) \setminus V(H)$, contributing a red edge $zr \in \Ered(G)$ and a blue edge $rt \in \Eblue(G)$,
\end{itemize}
so that 
\begin{align}
  V(G) &= V(H) \sqcup \bigsqcup_{(z, r) \in \mathcal{M}(G)} \{r\} \sqcup \bigsqcup_{(z, r, t) \in \mathcal{S}(G)} \{r, t\}, \\
  \Eblue(G) &= E(H) \sqcup \{rt \mid (z, r, t) \in \mathcal{S}(G)\}, \\
  \Ered(G)  &= \{zr \mid (z, r) \in \mathcal{M}(G)\} \sqcup \{zr \mid (z, r, t) \in \mathcal{S}(G)\}.
\end{align}
For a red--blue stalk $(z, r, t) \in \mathcal{S}(G)$, we call the red edge $zr$ its \emph{base} and the blue edge $rt$ its \emph{tip}.
We refer to each element of $\mathcal{M}(G) \cup \mathcal{S}(G)$ as a \emph{branch} attached to its vertex $z \in V(H)$ (Figure~\ref{fig:branches}).
Because every edge between $V(H)$ and $V(G) \setminus V(H)$ is red, for any given body-and-branch position $G$, the body $H$ is uniquely determined as the connected component of $g$ in $(V(G), \Eblue(G))$, and consequently $\mathcal{M}(G)$ and $\mathcal{S}(G)$ are also uniquely determined by $G$.

Notice that the class of body-and-branch positions is closed under edge cuts: for any body-and-branch position $G$ and any $e \in E(G)$, the position $G^e$ is again a body-and-branch position.
We remark that a cut of the tip $rt$ of $(z, r, t) \in \mathcal{S}(G)$ leaves a mark $(z, r)$;
that is, it removes the stalk $(z, r, t)$ from $\mathcal{S}(G)$ and adds a mark $(z, r)$ to $\mathcal{M}(G)$.

A vertex $z$ of the body $H$ is \emph{marked} in $G$ if it carries at least one mark and \emph{unmarked} otherwise.
We define $V_{\mathrm{mark}}(G)$ as the set of marked vertices of $H$. Namely,
\begin{align}
  V_{\mathrm{mark}}(G) \coloneqq \{z \in V(H) \mid (z,u) \in \mathcal{M}(G) \text{ for some } u\}.
\end{align}

For a body-and-branch position $G$ with body $H$, we define
\begin{align}
  \vlow(G) \coloneqq |E(H)| - |\mathcal{M}(G)| - \frac12|\mathcal{S}(G)|, \label{eq:book}
\end{align}
which is a lower bound on the game value, as the following lemma shows.

\begin{lemma}
\label{lem:bound}
For any body-and-branch position $G$, we have $v(G) \ge \vlow(G)$.
\end{lemma}

\begin{proof}
Let $H$ be the body of $G$, and form $\widehat{G}$ by moving a branch $T$ from a vertex $z \in V(H) \setminus \{g\}$ to $g$, as in Figure~\ref{fig:branches}. We prove by induction on $\edgecount{G}$ that
\begin{equation}
  v(G)-v(\widehat{G})\ge 0. \label{eq:mgsel80ocpp5}
\end{equation}
In the difference game $G-\widehat{G}$, each edge of $G$ has a counterpart of the opposite color in $-\widehat{G}$, including the relocated edge.
To prove \eqref{eq:mgsel80ocpp5}, we show that Left can win moving second by responding to Right's first cut with the corresponding cut in the other component.
We write $G'$ and $\widehat{G}'$ for the positions after these cuts in $G$ and $\widehat{G}$, respectively.

\begin{proofcases}
\item \emph{The red edge attaching $T$ to the body is cut.} The positions $G'$ and $\widehat{G}'$ coincide, so that $v(G' - \widehat{G}') = 0$.
\item \emph{The blue tip of $T$ is cut.} The positions $G'$ and $\widehat{G}'$ differ only in the location of the resulting mark. Hence, the induction hypothesis gives $v(G')\ge v(\widehat{G}')$.
\item \emph{An edge outside $T$ is cut, leaving $z$ connected to $g$.}
The positions $G'$ and $\widehat{G}'$ differ only in the location of $T$.
Hence, the induction hypothesis gives $v(G')\ge v(\widehat{G}')$.
\item \emph{An edge outside $T$ is cut, disconnecting $z$ from $g$.}
The branch $T$ falls in $G'$, whereas its counterpart remains at the ground in $\widehat{G}'$.
Therefore, $v(G' - \widehat{G}') = -v(T) > 0$ because
the branch $T$, attached directly to the ground, has value $-1$ for a red mark and $-1/2$ for a red--blue stalk.
\end{proofcases}
Thus, Left's reply always leaves a position of nonnegative value with Right to move, proving~\eqref{eq:mgsel80ocpp5}.

Let $G^{\ast}$ be the position obtained by relocating the branches attached to non-ground vertices of $G$ to the ground $g$, one by one.
Then
\begin{align}
v(G) \eqlab{A}\ge v(G^{\ast}) \eqlab{B}= |E(H)| - |\mathcal{M}(G)| - \frac12|\mathcal{S}(G)| = \vlow(G),
\end{align}
where
(A) follows by repeatedly applying \eqref{eq:mgsel80ocpp5},
and (B) follows because $G^{\ast}$ is the disjunctive sum of the body $H$,
which consists of $|E(H)|$ blue edges and has value $|E(H)|$, together with $|\mathcal{M}(G)|$ single red edges at $g$, each of value $-1$, and $|\mathcal{S}(G)|$ red--blue stalks at $g$, each of value $-1/2$.
\end{proof}

The next lemma allows Left to disregard a cut that would also drop another blue edge, because cutting that other edge gives Left a strictly better option. The analogous statement holds for Right and red edges, although only the blue-edge version is needed here.

\begin{lemma}
\label{lem:dom}
Let $G$ be any \BRH{} position and let $e, f \in \Eblue(G)$ be distinct blue edges.
If $f \notin \Eblue(G^e)$, then $e \in \Eblue(G^f)$ and $G^e = (G^f)^e$;
in particular, $v(G^e) < v(G^f)$.
Consequently, any Left option $G^e$ of $G$ with maximum game value among all Left options satisfies $\Eblue(G^e) = \Eblue(G) \setminus \{e\}$.
\end{lemma}

\begin{proof}
Assume $f \notin \Eblue(G^e)$.
Then $f$ lies in the connected component separated from $g$ by the bridge $e$ in $G$.
Hence, the edge $e$ remains in $G^f$, and subsequently cutting $e$ from $G^f$ yields the position $G^e$.
Namely, $G^e$ is a Left option of $G^f$, so that $v(G^e) < v(G^f)$ by \eqref{eq:monotone}.
\end{proof}

%%%%%%%%%%%%%%%%%%%%%%%%%%%%%
\section[Polynomial-Time Reduction from the Maker--Breaker Game]
        {Polynomial-Time Reduction\\from the Maker--Breaker Game}
\label{sec:construction}
%%%%%%%%%%%%%%%%%%%%%%%%%%%%%

In this section, we present a polynomial-time reduction from the Maker--Breaker game~\cite{rw} to prove the $\PSP$-hardness of \BRH{}.
Section~\ref{sec:mb-game} reviews the Maker--Breaker game, and Section~\ref{sec:mb-construction} constructs the \BRH{} instance corresponding to a given Maker--Breaker game instance.
Section~\ref{sec:reduction-outline} outlines the proof of correctness of the construction and gives the lemmas used in the proof.

\subsection{Maker--Breaker Game}
\label{sec:mb-game}

The Maker--Breaker game is defined by the following ruleset.
An instance is a hypergraph $(X, \CC)$ consisting of a finite set $X$ and a family $\CC = \{C_1, C_2, \dots, C_m\}$ of nonempty subsets of $X$.
We call each $x \in X$ a \emph{variable} and each $C_j \in \CC$ a \emph{clause}.
Two players, \emph{Maker} and \emph{Breaker}, alternately claim one unclaimed variable in $X$, with Maker moving first, until all variables have been claimed.
Maker wins if Maker claims all variables in some clause $C_j \in \CC$.
Otherwise, Breaker wins.

Rahman and Watson~\cite[Corollary~17]{rw} showed that deciding whether Maker has a winning strategy is $\PSP$-complete when the input $(X, \CC)$ is given explicitly by listing the variables in $X$ and the elements of each clause $C_j \in \CC$.\footnote{They showed that the problem remains $\PSP$-complete even when every clause has size~$6$; however, our reduction does not restrict the clause size to~$6$.}

We may restrict attention to instances in which every variable occurs in at least one clause and the number of variables is even, for the following reasons.
Kutz~\cite[Lemma~1]{kutz2005} showed that Maker wins on the disjoint union of two hypergraphs if and only if Maker wins on at least one of them.
Each variable occurring in no clause forms a one-vertex component on which Breaker wins, so deleting all such variables preserves the winner.
Furthermore, if the number of remaining variables is odd, taking the disjoint union of two copies of the instance makes the number even, preserving the winner by the same lemma.
These operations can be performed in linear time with respect to the input size.

In what follows, fix such an instance $(X,\CC)$ and put $n \coloneqq |X|$, which is even.
For each variable $x \in X$, let $J_x \coloneqq \{j \in [m] \mid x \in C_j\} = \{j_1(x),\dots,j_{|J_x|}(x)\}$, with the indices listed in increasing order. We omit $x$ from $j_i(x)$ when it is clear from context.

\subsection{The Construction of the Instance of \BRH{}}
\label{sec:mb-construction}
From the instance $(X, \CC)$, we construct a body-and-branch position $G_0$ with body $H_0$ as follows.

\begin{enumerate}
\item \emph{The body $H_0$:}
As described below, it consists of variable gadgets corresponding to the variables, together with vertices and edges corresponding to the clauses.

\begin{enumerate}
\item \emph{Variable gadgets:}
For each $x \in X$, define the vertex sets
\begin{align}
  A_x \coloneqq \{a_{x,i}, b_{x,i} \mid i \in [|J_x|]\}, \qquad
  U_x \coloneqq \{u_{x,i} \mid i \in [|J_x|]\}
\end{align}
together with a vertex $s_x$, and define the \emph{pre-subdivision edge} set
\begin{align}
  F_x \coloneqq{}
  &\{a_{x,i} b_{x,i},\, a_{x,i} u_{x,i},\, u_{x,i} b_{x,i} \mid i \in [|J_x|]\} 
  \notag\\
  &{}\cup \{b_{x,i} a_{x,i+1} \mid i \in [|J_x| - 1]\}
   \cup \{s_x b_{x,|J_x|},\, s_x a_{x,1}\}.
\end{align}
For each edge $pq \in F_x$, introduce a \emph{subdivision vertex} $w_{x,pq}$ and let
\begin{align}
  W_x \coloneqq \{w_{x,pq} \mid pq \in F_x\}, \qquad
  V_x \coloneqq A_x \cup W_x \cup U_x \cup \{s_x\}.
\end{align}
We define the edge set $\Eint{x}$ by
\begin{align}
  \Eint{x} \coloneqq \{p w_{x,pq},\, q w_{x,pq},\, g w_{x,pq} \mid pq \in F_x\} \cup \{gu \mid u\in U_x\}.
\end{align}
The subgraph $(V_x \cup \{g\}, \Eint{x})$ forms the \emph{variable gadget} for $x$ (Figure~\ref{fig:gadget}).

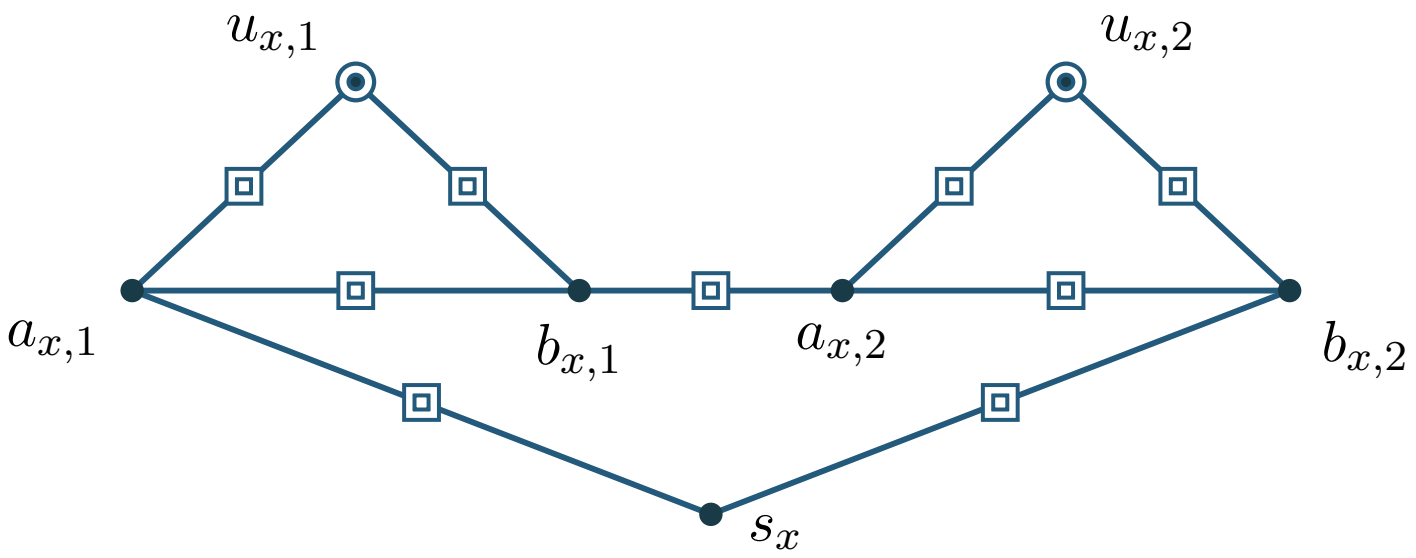
\begin{figure}[!htbp]
\centering
\begin{tikzpicture}[x=1.16cm,y=1.00cm]
 \coordinate (a1) at (0,0);       \coordinate (b1) at (2.55,0);
 \coordinate (a2) at (4.05,0);    \coordinate (b2) at (6.60,0);
 \coordinate (u1) at (1.275,1.38); \coordinate (u2) at (5.325,1.38);
 \coordinate (s) at (3.30,-1.48);
 \foreach \p/\q/\midpoint in {
   a1/b1/wab1,a1/u1/wau1,u1/b1/wub1,b1/a2/wbridge,
   a2/b2/wab2,a2/u2/wau2,u2/b2/wub2,b2/s/wbs,s/a1/wsa}{
   \coordinate (\midpoint) at ($(\p)!.5!(\q)$);
   \draw[bodyedge] (\p)--(\midpoint)--(\q);
 }
 \foreach \p in {wab1,wau1,wub1,wbridge,wab2,wau2,wub2,wbs,wsa}
   \node[gmidv] at (\p) {};
 \foreach \p in {a1,b1,a2,b2,s} \node[dotv] at (\p) {};
 \foreach \p in {u1,u2} \node[gdotv] at (\p) {};
 \node[lab,anchor=north east] at ($(a1)+(-.13,-.14)$) {$a_{x,1}$};
 \node[lab,anchor=north]      at ($(b1)+(0,-.16)$)     {$b_{x,1}$};
 \node[lab,anchor=north]      at ($(a2)+(0,-.16)$)     {$a_{x,2}$};
 \node[lab,anchor=north west] at ($(b2)+(.13,-.14)$)    {$b_{x,2}$};
 \node[lab,anchor=south east] at ($(u1)+(-.14,.10)$)    {$u_{x,1}$};
 \node[lab,anchor=south west] at ($(u2)+(.14,.10)$)     {$u_{x,2}$};
 \node[lab,anchor=west] at ($(s)+(.16,-.12)$) {$s_x$};
 \node[figtitle,anchor=south] at (3.30,2.15) {Variable gadget for $x$, $|J_x|=2$};
\end{tikzpicture}
\caption{The variable gadget for a variable $x$ appearing in two clauses.
Double circles and double squares indicate vertices with a blue edge to $g$.}
\label{fig:gadget}
\end{figure}

\item \emph{Vertices and edges corresponding to clauses:} Introduce a dedicated vertex $c_j$ for each clause $C_j \in \CC$, and define
\begin{align*}
  V_{\mathrm{cl}} &\coloneqq \{c_j \mid j \in [m]\}, \qquad
  \Eclground \coloneqq \{g c_j \mid j \in [m]\}, \\
  \Ecl{x} &\coloneqq \{u_{x,i} c_{j_i(x)} \mid i \in [|J_x|]\} \quad \text{for each } x \in X.
\end{align*}
\end{enumerate}

The body $H_0 = (V(H_0), E(H_0))$ of $G_0$ is then defined by
\begin{align}
  V(H_0) \coloneqq \{g\} \sqcup \bigsqcup_{x \in X} V_x \sqcup V_{\mathrm{cl}}, \qquad
  E(H_0) \coloneqq \bigsqcup_{x \in X} \bigl(\Eint{x} \sqcup \Ecl{x}\bigr) \sqcup \Eclground.
\end{align}

\item \emph{Marks and red--blue stalks:}
Attach marks and red--blue stalks to $H_0$ as follows.

\begin{enumerate}
\item Attach one mark to each $z \in V(H_0) \setminus (\{g\} \cup \{s_x \mid x \in X\})$.
\item Attach one red--blue stalk $(s_x, r_x, t_x)$ to $s_x$ for each $x \in X$.
\item Let $M_{\neq g}$ be the number of marks attached in step~(a), and set
\begin{equation}
 M_g \coloneqq |E(H_0)| - M_{\neq g} - \frac{n}{2}. \label{eq:padding}
\end{equation}
Attach $M_g$ marks to the ground $g$.
The number $M_g$ is indeed a nonnegative integer because $n$ is even and
\begin{align}
  \begin{aligned}
    |E(H_0)|
    \eqlab{A}\ge |V(H_0)| - 1
    = |V(H_0) \setminus \{g\}|
    \eqlab{B}= M_{\neq g} + n 
    \ge M_{\neq g} + \frac{n}{2},
  \end{aligned}
\end{align}
where
(A) follows since $H_0$ is connected,
and (B) follows because every $z \in V(H_0) \setminus (\{g\} \cup \{s_x \mid x \in X\})$ is given a mark in step~(a).
\end{enumerate}
\end{enumerate}

The resulting initial position $G_0$ satisfies
\begin{align}
  \vlow(G_0) = |E(H_0)| - |\mathcal{M}(G_0)| - \frac12|\mathcal{S}(G_0)|
  \eqlab{A}= |E(H_0)| - \left(|E(H_0)| - \frac{n}{2}\right) - \frac{n}{2} = 0,
  \label{eq:balanced}
\end{align}
where
(A) follows from $|\mathcal{M}(G_0)| = M_{\neq g} + M_{g} = |E(H_0)| - n/2$ and $|\mathcal{S}(G_0)| = n$.

\begin{example}
\label{ex:construction}
Take the instance with variables $x_1,x_2,x_3,x_4$ and clauses $C_1=\{x_1,x_2\}$ and $C_2=\{x_2,x_3,x_4\}$.
Figure~\ref{fig:full-instance} shows the resulting position $G_0$. Its body has $84$ edges and $41$ marked non-ground vertices, so~\eqref{eq:padding} gives $84-41-4/2=41$ marks at $g$.

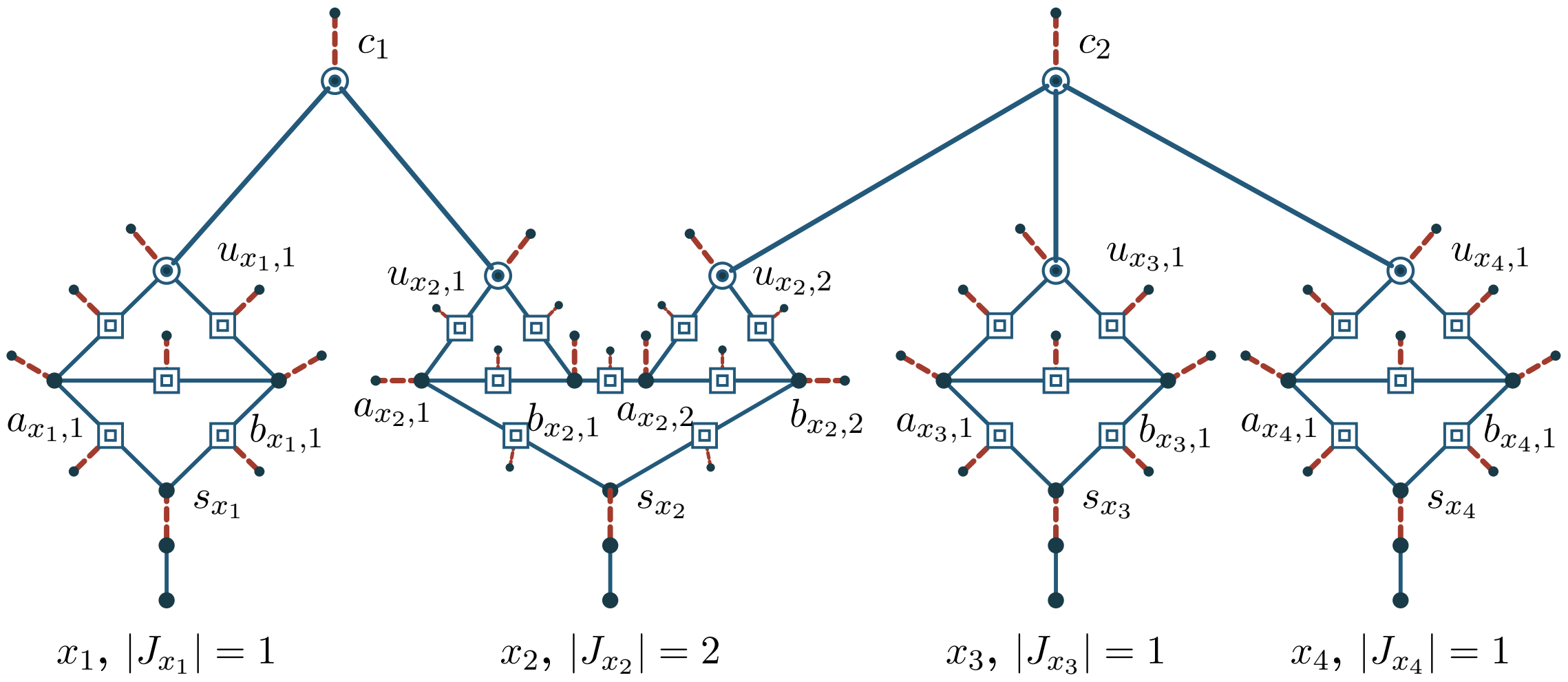
\begin{figure}[!htbp]
\centering
\begin{tikzpicture}[x=0.98cm,y=0.96cm]
 \foreach \clause/\xpos in {1/-4.40,2/2.67}{
   \draw[redbranch] (\xpos,3.60)--++(0,0.68) node[dotv,minimum size=3pt] {};
   \node[gdotv,label={[font=\small\bfseries]above right:$c_{\clause}$}]
     (clause\clause) at (\xpos,3.60) {};
 }

 % Variables appearing in a single clause
 \foreach \varindex/\xpos/\markdx in {1/-6.05/-.35,3/2.67/-.35,4/6.05/.35}{
 \begin{scope}[shift={(\xpos,0.6)}]
   \coordinate (a) at (-1.1,0); \coordinate (b) at (1.1,0);
   \coordinate (u) at (0,1.1); \coordinate (s) at (0,-1.1);
   \coordinate (wab) at (0,0);
   \coordinate (wau) at (-0.55,0.55); \coordinate (wbu) at (0.55,0.55);
   \coordinate (was) at (-0.55,-0.55); \coordinate (wbs) at (0.55,-0.55);

   \draw[bodyedge] (a)--(wab)--(b);
   \draw[bodyedge] (a)--(wau)--(u)--(wbu)--(b);
   \draw[bodyedge] (a)--(was)--(s)--(wbs)--(b);

   \draw[redbranch] (a)--++(-0.42,0.25) node[dotv,minimum size=2.8pt] {};
   \draw[redbranch] (b)--++(0.42,0.25) node[dotv,minimum size=2.8pt] {};
   \draw[redbranch] (u)--++(\markdx,0.42) node[dotv,minimum size=2.8pt] {};
   \draw[redbranch] (wab)--++(0,0.45) node[dotv,minimum size=2.8pt] {};
   \draw[redbranch] (wau)--++(-0.36,0.36) node[dotv,minimum size=2.8pt] {};
   \draw[redbranch] (wbu)--++(0.36,0.36) node[dotv,minimum size=2.8pt] {};
   \draw[redbranch] (was)--++(-0.36,-0.36) node[dotv,minimum size=2.8pt] {};
   \draw[redbranch] (wbs)--++(0.36,-0.36) node[dotv,minimum size=2.8pt] {};

   \coordinate (r) at (0,-1.65); \coordinate (t) at (0,-2.2);
   \draw[redbranch] (s)--(r); \draw[bodyedge] (r)--(t);
   \node[dotv] at (r) {}; \node[dotv] at (t) {};

   \foreach \pt in {a,b,s} \node[dotv] at (\pt) {};
   \node[gdotv] (port\varindex) at (u) {};
   \foreach \pt in {wab,wau,wbu,was,wbs} \node[gmidv] at (\pt) {};

   \node[lab,anchor=north] at ($(a)+(-.08,-.27)$) {$a_{x_{\varindex},1}$};
   \node[lab,anchor=north] at ($(b)+(.08,-.27)$) {$b_{x_{\varindex},1}$};
   \node[lab,anchor=west] at ($(u)+(.43,.13)$) {$u_{x_{\varindex},1}$};
   \node[lab,anchor=west] at ($(s)+(.19,-.14)$) {$s_{x_{\varindex}}$};
   \node[figtitle,anchor=north] at (0,-2.45) {$x_{\varindex}$, $|J_{x_{\varindex}}|=1$};
 \end{scope}
 }

 % Variable appearing in both clauses
 \begin{scope}[shift={(-1.70,0.6)}]
   \coordinate (a1) at (-1.85,0); \coordinate (b1) at (-0.35,0);
   \coordinate (a2) at (0.35,0); \coordinate (b2) at (1.85,0);
   \coordinate (u1) at (-1.1,1.05); \coordinate (u2) at (1.1,1.05);
   \coordinate (s) at (0,-1.1);

   \foreach \p/\q/\dx/\dy in {
     a1/b1/0/.31,a1/u1/-.23/.20,u1/b1/.22/.23,b1/a2/0/.30,
     a2/b2/0/.31,a2/u2/-.22/.23,u2/b2/.23/.20,b2/s/.06/-.32,s/a1/-.06/-.32}{
     \coordinate (wm) at ($(\p)!.5!(\q)$);
     \draw[bodyedge] (\p)--(\q);
     \draw[redbranch,line width=.95pt,dash pattern=on 1.5pt off .9pt]
       (wm)--++(\dx,\dy) node[dotv,minimum size=2.3pt] {};
     \node[gmidv] at (wm) {};
   }

   % Marks on the non-subdivision vertices of x_2
   \draw[redbranch] (a1)--++(-0.45,0) node[dotv,minimum size=2.8pt] {};
   \draw[redbranch] (b2)--++(0.45,0) node[dotv,minimum size=2.8pt] {};
   \draw[redbranch] (b1)--++(0,0.45) node[dotv,minimum size=2.8pt] {};
   \draw[redbranch] (a2)--++(0,0.45) node[dotv,minimum size=2.8pt] {};
   \draw[redbranch] (u1)--++(0.32,0.42) node[dotv,minimum size=2.8pt] {};
   \draw[redbranch] (u2)--++(-0.32,0.42) node[dotv,minimum size=2.8pt] {};

   \foreach \p in {a1,b1,a2,b2,s} \node[dotv] at (\p) {};
   \node[gdotv] (port21) at (u1) {};
   \node[gdotv] (port22) at (u2) {};

   \coordinate (r) at (0,-1.65); \coordinate (t) at (0,-2.2);
   \draw[redbranch] (s)--(r); \draw[bodyedge] (r)--(t);
   \node[dotv] at (r) {}; \node[dotv] at (t) {};

   \node[lab,anchor=north] at ($(a1)+(-.28,-.12)$) {$a_{x_2,1}$};
   \node[lab,anchor=north] at ($(b1)+(-.10,-.16)$) {$b_{x_2,1}$};
   \node[lab,anchor=north] at ($(a2)+(.10,-.16)$) {$a_{x_2,2}$};
   \node[lab,anchor=north] at ($(b2)+(.28,-.12)$) {$b_{x_2,2}$};
   \node[lab,anchor=east] at ($(u1)+(-.23,-.06)$) {$u_{x_2,1}$};
   \node[lab,anchor=west] at ($(u2)+(.23,-.06)$) {$u_{x_2,2}$};
   \node[lab,anchor=west] at ($(s)+(.19,-.14)$) {$s_{x_2}$};
   \node[figtitle,anchor=north] at (0,-2.45) {$x_2$, $|J_{x_2}|=2$};
 \end{scope}

 % One edge for each variable occurrence in each clause.
 \draw[bodyedge,line width=1.35pt] (port1)--(clause1);
 \draw[bodyedge,line width=1.35pt] (port21)--(clause1);
 \draw[bodyedge,line width=1.35pt] (port22)--(clause2);
 \draw[bodyedge,line width=1.35pt] (port3)--(clause2);
 \draw[bodyedge,line width=1.35pt] (port4)--(clause2);
\end{tikzpicture}
\caption{The position $G_0$ for $C_1=\{x_1,x_2\}$ and $C_2=\{x_2,x_3,x_4\}$.
Double circles and double squares indicate vertices with a blue edge to $g$.
The $41$ marks at $g$ are omitted.}
\label{fig:full-instance}
\end{figure}
\end{example}

\subsection{Outline of the Proof of Correctness}
\label{sec:reduction-outline}

We prove in Section~\ref{sec:maker} that if Maker has a winning strategy in $(X, \mathcal{C})$, then $v(G_0) > 0$,
and in Section~\ref{sec:breaker} that if Breaker has a winning strategy in $(X, \mathcal{C})$, then $v(G_0) \leq 0$,
establishing that the construction $(X, \CC) \mapsto G_0$ satisfies
\begin{align*}
  \text{Maker wins} &\iff v(G_0) > 0
        \iff \text{Left has a first-player winning strategy from $G_0$}.
\end{align*}
By construction, the initial position $G_0$ satisfies
$|V(G_0)| + |E(G_0)| = O\bigl(n + m + \sum_{j = 1}^m |C_j|\bigr)$ and can be constructed in polynomial time. This establishes $\PSP$-hardness.

We now give an intuitive explanation of the reduction.

In $G_0$, red marks and red--blue stalks, both of which have negative values, are attached to a body consisting solely of blue edges.
In the intended course of play, as long as stalks remain, both players cut edges of their own color on the stalks; playing on the stalk at $s_x$ corresponds to claiming the variable $x$ in the Maker--Breaker game.

Once the players have cut all the stalks (i.e., claimed all the variables) without cutting an edge outside the stalks, 
the resulting position consists of the body together with as many marks as there are edges in the body.
Since $n$ is even, Left moves next.
Because the two players have the same number of edges, Right wins if each player removes only a single edge of their own color on each turn.
Conversely, if Left can drop even a single mark while removing blue edges one by one, then Left wins by the edge-count advantage.
Thus, the decisive question is whether Right can resolve every mark without losing any of them to Left's cuts.

A stalk whose tip is cut by Left leaves a mark, whereas a stalk whose base is cut by Right leaves no mark.
Consequently, when the two players alternate playing on stalks until none remain, exactly $n/2$ of the initial $n$ stalks survive as marks.
Because this count is fixed regardless of which player claims which stalks,
the phase of cutting stalks is a contest over the placement of these $n/2$ surviving marks.

After this phase, if Maker has claimed all the variables in some clause, then $s_x$ remains marked for every variable $x$ of that clause, leaving more marks in that region than Right can defend at once.
By attacking this region, Left can force a position in which some marked vertex other than $g$ is incident to only a single blue edge, and then win by cutting that edge, as shown in Lemma~\ref{lem:capture} below.
Hence, if Maker has a winning strategy, Left wins moving first.

Conversely, if Breaker has claimed at least one variable from every clause, then after the stalks have been cut, each clause $C_j$ contains a variable $x$ claimed by Breaker for which $s_x$ is unmarked.
The surviving marks are sufficiently dispersed that Right can win while keeping every marked vertex other than $g$ incident to at least two edges of the body at the start of each Left turn.

\begin{lemma}
\label{lem:capture}
Let $G$ be a subposition of $G_0$ with body $H = (V(H), E(H))$, and suppose that $|\mathcal{S}(G)| = \vlow(G) = 0$.
If a marked vertex $z \ne g$ has $\deg_H(z) = 1$, then cutting the unique edge $e \in E(H)$ incident to $z$ yields a Left option $G^L \coloneqq G^e$ with $v(G^L) \ge 0$.
In particular, $v(G) > 0$, so Left wins moving first from $G$.
\end{lemma}
\begin{proof}
Since $z \in V(H) \setminus \{g\}$ and $\deg_H(z) = 1$, deleting $e$ from $H$ splits $H$ into the connected component $H'$ on $V(H) \setminus \{z\}$ containing $g$ and the isolated vertex $z$.
Thus $E(H') = E(H) \setminus \{e\}$, so
\begin{align}
|E(H')| = |E(H)| - 1. \label{eq:hiem5bps5fgu}
\end{align}
Since $z$ is marked and $G$ is a subposition of $G_0$, the unique mark on $z$ falls,
so
\begin{align}
|\mathcal{M}(G^L)| = |\mathcal{M}(G)| - 1. \label{eq:rnxfw0sa4crv}
\end{align}
Therefore,
\begin{align}
  v(G)
  &\eqlab{A}> v(G^L)
  \eqlab{B}\ge \vlow(G^L) 
  \eqlab{C}= |E(H')| - |\mathcal{M}(G^L)| - \frac12|\mathcal{S}(G^L)| 
  \notag\\
  &\eqlab{D}= (|E(H)| - 1) - (|\mathcal{M}(G)| - 1) 
  \eqlab{E}= \vlow(G)
  = 0,
\end{align}
where
(A) follows from \eqref{eq:monotone},
(B) follows from Lemma~\ref{lem:bound},
(C) follows from \eqref{eq:book},
(D) follows from \eqref{eq:hiem5bps5fgu}, \eqref{eq:rnxfw0sa4crv}, and $|\mathcal{S}(G)| = 0$,
and (E) follows from $|\mathcal{S}(G)| = \vlow(G) = 0$.
\end{proof}

Conversely, if every marked vertex other than $g$ has degree at least two in the body,
then a cut in the body cannot drop a mark unless another blue edge also falls.

\begin{lemma}
\label{lem:protect}
Let $G$ be a subposition of $G_0$ with body $H = (V(H), E(H))$ such that $\deg_H(z) \ge 2$ for every marked vertex $z \ne g$.
For any $e \in E(H)$, if $\Eblue(G^e) = \Eblue(G) \setminus \{e\}$, then $\mathcal{M}(G^e) = \mathcal{M}(G)$.
\end{lemma}

\begin{proof}
For the sake of contradiction,
assume that $\Eblue(G^e) = \Eblue(G) \setminus \{e\}$ and that cutting $e$ disconnects some marked vertex $z$ from $g$.
Since $\deg_H(z) \ge 2$, there is an edge $e' \in \Eblue(G)$ distinct from $e$ and incident to $z$,
and $e'$ must fall along with $z$ into a disconnected component, contradicting the assumption $\Eblue(G^e) = \Eblue(G) \setminus \{e\}$.
\end{proof}

We remark that every non-ground vertex of $H_0$ has degree at least $2$ by construction.
More precisely, the degrees of all non-ground vertices in $H_0$ are as follows.
For every $x \in X$, we have
\begin{align}
\deg_{H_0}(z)
= \begin{cases}
3 &\,\,\text{if}\,\, z \in A_x \cup W_x, \\
4 &\,\,\text{if}\,\, z \in U_x,\\
2 &\,\,\text{if}\,\, z = s_x;
\end{cases}
\label{eq:init-var-degree}
\end{align}
for every $j \in [m]$, we have
\begin{equation}
\deg_{H_0}(c_j) = 1 + |C_j|.
\label{eq:init-deg}
\end{equation}

%%%%%%%%%%%%%%%%%%%%%%%%%%%%%%%%%%%%%%%%%%%%%%%%%%%%%%%%%%%%%
\section{If Maker Wins, then \texorpdfstring{$v(G_0) > 0$}{v(G0) > 0}}
\label{sec:maker}
%%%%%%%%%%%%%%%%%%%%%%%%%%%%%%%%%%%%%%%%%%%%%%%%%%%%%%%%%%%%%

For a play history $h$ of the Maker--Breaker game (i.e., the sequence of variables claimed by the two players so far),
we introduce the sets $\made(h)$ and $\blocked(h)$ of variables claimed by Maker and Breaker, respectively, as follows.

\begin{definition}
A \emph{history} is a sequence of pairwise distinct variables in $X$.
For any even-length history $h = (x_1, y_1, \dots, x_t, y_t)$ with $0 \le t \le n/2$, we define
$\made(h) \coloneqq \{x_1, \dots, x_t\}$,
$\blocked(h) \coloneqq \{y_1, \dots, y_t\}$,
$X_{\mathrm{done}}(h) \coloneqq \made(h) \cup \blocked(h)$,
and $\unclaimed(h) \coloneqq X \setminus X_{\mathrm{done}}(h)$.
\end{definition}
Note that $|\made(h)| = |\blocked(h)| = t$.
For an even-length history $h$, we write $(h,x,y)$ for the sequence $(x_1,y_1,\dots,x_t,y_t,x,y)$ obtained by appending $x$ and then $y$ to $h$.

We now prove the main proposition of this section.

\begin{proposition}
\label{prop:maker}
If Maker has a winning strategy, then $v(G_0) > 0$.
\end{proposition}

In the proof, we construct a winning strategy for Left in \BRH{} from Maker's winning strategy in the Maker--Breaker game.
The strategy consists of two phases, Phase~1 and Phase~2.
As outlined in Section~\ref{sec:reduction-outline}, Phase~1 is the stage in which both players cut edges of their own color on the corresponding stalks according to play in the Maker--Breaker game.
In Phase~2, Left attacks the marks associated with a clause all of whose variables have been claimed by Maker,
allowing Left to force a position satisfying the hypotheses of Lemma~\ref{lem:capture} through an appropriate sequence of moves and win by dropping a mark when cutting a blue edge.

\begin{proof}[Proof of Proposition \ref{prop:maker}]
Fix a winning strategy $\tau$ for Maker, represented as a mapping that takes any even-length history $h = (x_1, y_1, \dots, x_t, y_t)$ with $0 \le t < n/2$ and returns Maker's next move $\tau(h) \in \unclaimed(h)$.
Call $h = (x_1, y_1, \dots, x_t, y_t)$ a \emph{$\tau$-consistent history} if $x_r = \tau((x_1, y_1, \dots, x_{r-1}, y_{r-1}))$ for all $r \in [t]$.
We describe a first-player winning strategy for Left from $G_0$ in the following two phases.

\emph{Phase 1: Resolving red--blue stalks.}
For $t = 0, 1, \dots, n/2$, as long as Right has replied only by cutting
intact stalks, we maintain the following invariant at the start of Left's turn $t+1$, with a $\tau$-consistent history $h_t = (x_1, y_1, \dots, x_t, y_t)$ and current position $G_t$ with body $H_t$:
\begin{enumerate}[label=\textnormal{(M\arabic*)}, leftmargin=3.2em]
  \item\label{inv:m-bal} $\vlow(G_t) = 0$ and $H_t = H_0$;
  \item\label{inv:m-stalk} $\mathcal{S}(G_t) = \{(s_x, r_x, t_x) \mid x \in \unclaimed(h_t)\}$;
  \item\label{inv:m-marks} $V_{\mathrm{mark}}(G_t) = V_{\mathrm{mark}}(G_0) \cup \{s_x \mid x \in \made(h_t)\}$.
\end{enumerate}
At $t = 0$, the empty history $h_0 = ()$ and $G_0$ satisfy~\ref{inv:m-bal}--\ref{inv:m-marks} by~\eqref{eq:balanced} and the construction of $G_0$.

Suppose $t < n/2$ and~\ref{inv:m-bal}--\ref{inv:m-marks} hold.
Let $x_{t+1} \coloneqq \tau(h_t) \in \unclaimed(h_t)$.
Left cuts the blue tip $r_{x_{t+1}} t_{x_{t+1}}$ of the stalk $(s_{x_{t+1}}, r_{x_{t+1}}, t_{x_{t+1}}) \in \mathcal{S}(G_t)$, yielding $G_t^L$.
This converts that stalk into a mark $(s_{x_{t+1}}, r_{x_{t+1}})$ on $s_{x_{t+1}}$ without affecting $H_0$ or any other branch, so $|\mathcal{S}(G_t^L)|=|\mathcal{S}(G_t)|-1$, $|\mathcal{M}(G_t^L)|=|\mathcal{M}(G_t)|+1$, and $\vlow(G_t^L) = -1/2$.
Consider Right's reply $e \in \Ered(G_t^L)$, yielding $G_t^{LR} \coloneqq (G_t^L)^{e}$.
\begin{proofcases}
  \item \emph{$e = s_{y} r_{y}$ for some $y \in \unclaimed(h_t) \setminus \{x_{t+1}\}$.} The stalk $(s_y, r_y, t_y)$ is removed without affecting $H_0$ or any mark.
  Thus $|\mathcal{S}(G_t^{LR})|=|\mathcal{S}(G_t^L)|-1$,
  restoring $\vlow(G_t^{LR}) = \vlow(G_t^L) - (-1/2) =  0$.
  With $h_{t+1}\coloneqq(h_t,x_{t+1},y)$ and $G_{t+1}\coloneqq G_t^{LR}$, conditions~\ref{inv:m-bal}--\ref{inv:m-marks} hold for the next round.
  
  \item \emph{Right cuts a mark.} Then $|\mathcal{M}(G_t^{LR})|=|\mathcal{M}(G_t^L)|-1$, and the body and remaining stalks are unchanged, so
  \begin{align}
  v(G_t^{LR}) \eqlab{A}\geq \vlow(G_t^{LR}) = \vlow(G_t^L) - (-1) = 1/2 > 0,
  \end{align}
  where (A) follows from Lemma~\ref{lem:bound}.
  Hence, Left has a winning strategy from $G_t^{LR}$.
\end{proofcases}

\emph{Phase 2: Attacking a completed clause.}
If Right always replies by cutting a stalk base in Phase~1, then after $n/2$ rounds the body is $H_0$, and $|\mathcal{S}(G_{n/2})| = \vlow(G_{n/2}) = 0$ by \ref{inv:m-bal} and \ref{inv:m-stalk}.
By~\ref{inv:m-marks}, every vertex marked in $G_0$ is still marked in $G_{n/2}$ and $s_x$ is marked for each $x\in\made(h_{n/2})$.

Since $\tau$ is winning, $\made(h_{n/2})$ contains a clause $C_j$.
Over the Left's next $|C_j|$ turns, Left cuts the unique edge from $U_x$ to $c_j$ for each $x\in C_j$, one edge per turn.
Both endpoints retain their edges to $g$, so each cut removes just that edge and lowers $\vlow$ to $-1$.
With no stalks left, Right removes a mark and restores $\vlow=0$ with each reply.
Let $\widehat{G}$ be the position after these $|C_j|$ cuts and Right's replies.
\begin{proofcases}
\item \emph{$c_j$ is marked in $\widehat G$.} 
Of the $1+|C_j|$ edges of $H_0$ incident to $c_j$ by~\eqref{eq:init-deg}, only $gc_j$ remains in $\widehat{G}$.
Hence, Left wins by Lemma~\ref{lem:capture}.
\item \emph{$c_j$ is unmarked in $\widehat G$.} 
One of Right's $|C_j|$ replies removed the mark on $c_j$, 
leaving at most $|C_j|-1$ replies for the $|C_j|$ distinct variable gadgets for $x \in C_j$.
Thus, for some $x \in C_j$, every vertex in $V_x$ that was marked at the end of Phase~1 is still marked,
so that
\begin{align}
\Eint{x} \subseteq E(\widehat G), \qquad
u_{x, i} c_j \notin E(\widehat{G}), \qquad
(V_x \setminus U_x) \cup \{u_{x, i}\} \subseteq V_{\mathrm{mark}}(\widehat G),
\end{align}
where $j = j_i(x)$.
Therefore, Lemma~\ref{lem:attack} below gives Left a first-player winning strategy from $\widehat{G}$.
\end{proofcases}
\end{proof}

\begin{lemma}
\label{lem:attack}
Let $G$ be a subposition of $G_0$ with body $H$, and suppose that $|\mathcal{S}(G)| = \vlow(G) = 0$.
If there exists a variable $x \in X$ satisfying conditions~\ref{cond:attack-edges}--\ref{cond:attack-clause}, then Left has a first-player winning strategy from $G$.
\begin{enumerate}[label=\textnormal{(\alph*)}]
  \item\label{cond:attack-edges} $\Eint{x} \subseteq E(H)$.
  \item\label{cond:attack-marks} Every vertex in $V_x \setminus U_x$ is marked in $G$.
  \item\label{cond:attack-clause} There exists a marked vertex $u_{x, i} \in U_x$ such that $u_{x,i} c_{j_i(x)} \notin E(H)$.
\end{enumerate}
\end{lemma}
\begin{proof}
Fix $x \in X$ and $i \in [|J_x|]$ as in~\ref{cond:attack-edges}--\ref{cond:attack-clause}, and write $a \coloneqq a_{x,i}$, $b \coloneqq b_{x,i}$, $u \coloneqq u_{x,i}$, and $w \coloneqq w_{x, ab}$.
Consider the following three internally vertex-disjoint $a$--$b$ paths in $H[V_x]$:
\begin{itemize}
  \item $P_1 \coloneqq (a, w, b)$;
  \item $P_2 \coloneqq (a, w_{x, au}, u, w_{x, ub}, b)$;
  \item $P_3$: the unique $a$--$b$ path in $H[V_x \setminus U_x]$ that contains $s_x$ and all vertices $a_{x,k},b_{x,k}$ with $k\in[|J_x|]$.
\end{itemize}
Let $\Theta \coloneqq P_1 \cup P_2 \cup P_3$.
By conditions \ref{cond:attack-edges}--\ref{cond:attack-clause}, every edge of $\Theta$ is present and every vertex of $\Theta$ is marked. 
Below, we describe a winning strategy for Left that forces a position in which a marked vertex of $\Theta$ satisfies the degree condition in Lemma~\ref{lem:capture}.

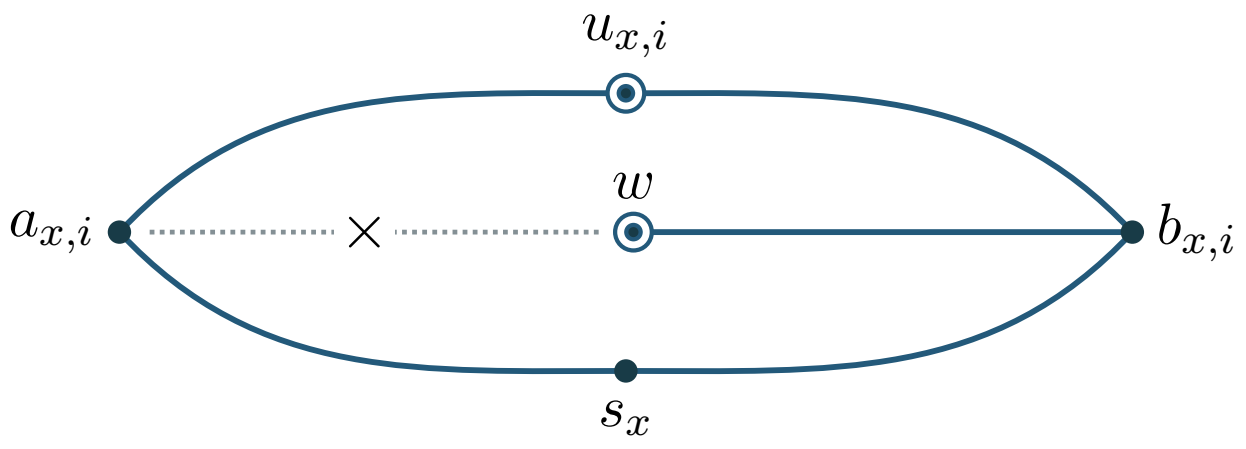
\begin{figure}[!htbp]
\centering
\begin{tikzpicture}[x=1cm,y=0.82cm]
 \coordinate (a) at (0,0); \coordinate (b) at (6.7,0); \coordinate (w) at (3.4,0);
 \coordinate (u) at (3.35,1.12); \coordinate (s) at (3.35,-1.12);
 \draw[bodyedge] (a) to[out=47,in=180] (u) to[out=0,in=133] (b);
 \draw[bodyedge] (a) to[out=-47,in=180] (s) to[out=0,in=-133] (b);
 \draw[bodyedge] (w)--(b);
 \draw[cutedge] (0.2,0)--(3.18,0);
 \node[font=\normalsize,text=black,fill=white,inner sep=1pt] at (1.62,0) {$\times$};
 \foreach \p in {a,b,s}\node[dotv] at (\p){};
 \foreach \p in {u,w}\node[gdotv] at (\p){};
 \node[lab,anchor=east] at ($(a)+(-0.10,0)$) {$a_{x,i}$};
 \node[lab,anchor=west] at ($(b)+(0.10,0)$) {$b_{x,i}$};
 \node[lab,anchor=south] at ($(w)+(0,0.20)$) {$w$};
 \node[lab,anchor=south] at ($(u)+(0,0.22)$) {$u_{x,i}$};
 \node[lab,anchor=north] at ($(s)+(0,-0.17)$) {$s_x$};
\end{tikzpicture}
\caption{The solid paths form $\Theta-aw$ after Left cuts $aw$, where $a=a_{x,i}$. The dotted segment with a cross represents the deleted edge.
The edge $u_{x,i}c_j$ was cut earlier, where $j=j_i(x)$.
Each curved segment represents a path that may contain several edges.
Double-outlined vertices each have a blue edge to $g$.}
\label{fig:theta}
\end{figure}

Left first cuts $aw$ (Figure~\ref{fig:theta}).
Then the body stays connected, and the cut of $aw$ lowers $\vlow$ to $-1$.
Since $|\mathcal{S}(G)|=0$, Right replies by removing a mark, restoring $\vlow=0$.

In the resulting position,
conditions~\ref{cond:attack-edges} and~\ref{cond:attack-clause}, together with~\eqref{eq:init-var-degree}, imply that
the three vertices $a,w,s_x$ have degree $2$ in $H-aw$, and every other vertex of $\Theta$ has degree $3$ in $H - aw$.
Because at most one vertex of $\Theta$ is now unmarked, 
we can choose a shortest path $z_0z_1\cdots z_\ell$ among the paths in $\Theta-aw$ that join two distinct vertices of $\{a,w,s_x\}$ and contain only marked vertices.
Its endpoints satisfy $\deg_{H-aw}(z_0) = \deg_{H-aw}(z_{\ell}) = 2$ and
its internal vertices satisfy $\deg_{H-aw}(z_1) = \cdots = \deg_{H-aw}(z_{\ell-1}) = 3$ since
we chose a shortest path.

Left cuts the edges of this path in order, starting at $z_0$ (Figure~\ref{fig:forced-path}). 
For each $j \in [\ell-1]$, cutting $z_{j-1}z_j$ makes $z_{j-1}$ a marked leaf.
Right must remove its mark immediately, or Lemma~\ref{lem:capture} applies at the start of Left's next turn.
If Right has made each of these forced replies, then the final cut makes both $z_{\ell-1}$ and $z_\ell$ marked leaves.
Since Right can remove only one mark, at least one of the two leaves is still marked on Left's next turn, and the same lemma gives Left a win.

For the following reasons, each of these $\ell$ cuts removes just one edge of the body and causes no mark to fall.
\begin{itemize}
\item Every vertex of $\Theta$ in $U_x\cup W_x$ retains its edge to $g$.
\item Every other vertex of $\Theta$ retains an edge to a vertex of $W_x$ and remains connected to $g$ because each endpoint of the path loses at most one incident edge and each internal vertex loses at most two during these cuts.
\item Vertices outside $\Theta$ are unaffected.
\end{itemize}

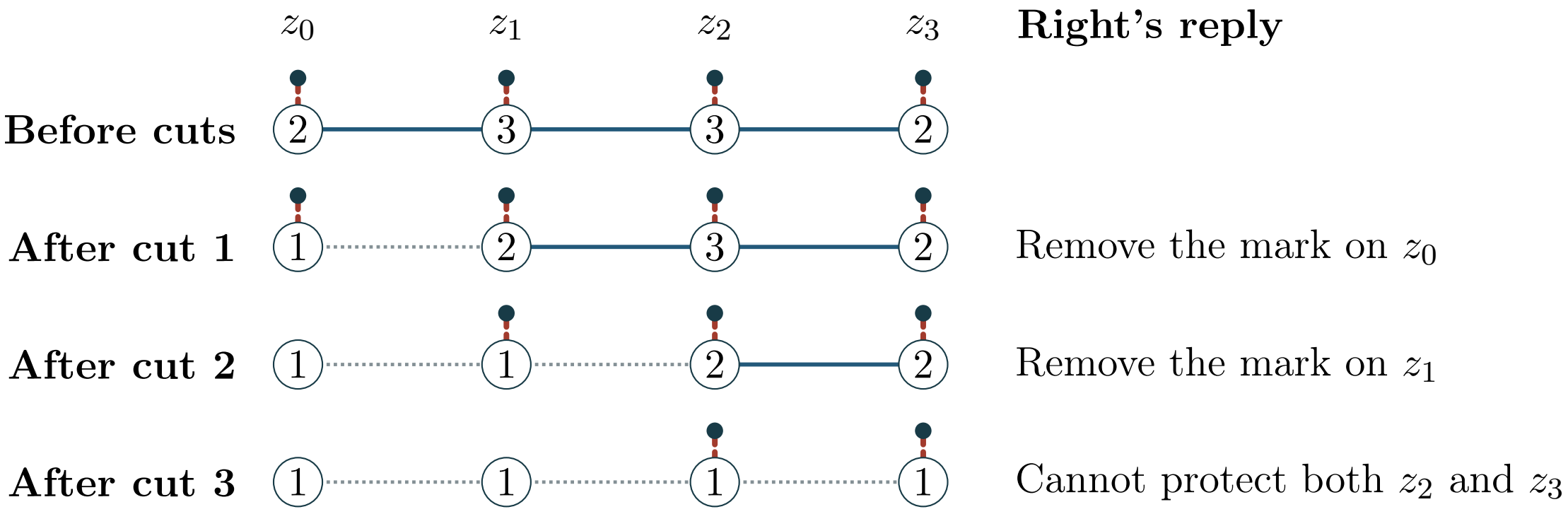
\begin{figure}[!htbp]
\centering
\begin{tikzpicture}[x=1cm,y=1cm]
 \foreach \j in {0,1,2,3}{
   \node[lab] at ({1.95*\j},0.95) {$z_{\j}$};
 }
 \node[figtitle,anchor=west] at (6.65,0.95) {Right's reply};
 \foreach \row/\da/\db/\dc/\dd/\note in {
   0/2/3/3/2/{},
   1/1/2/3/2/{Remove the mark on $z_0$},
   2/1/1/2/2/{Remove the mark on $z_1$},
   3/1/1/1/1/{Cannot protect both $z_2$ and $z_3$}}{
  \begin{scope}[shift={(0,{-1.1*\row})}]
   \ifnum\row=0
     \node[figtitle,anchor=east] at (-0.5,0) {Before cuts};
   \else
     \node[figtitle,anchor=east] at (-0.5,0) {After cut \row};
   \fi
   \foreach \j in {0,1,2}{
     \ifnum\j<\row
       \draw[cutedge] ({1.95*\j},0)--({1.95*(\j+1)},0);
     \else
       \draw[bodyedge] ({1.95*\j},0)--({1.95*(\j+1)},0);
     \fi
   }
   \foreach \j/\numdegree in {0/\da,1/\db,2/\dc,3/\dd}{
     \ifnum\numexpr\j+1\relax<\row\relax\else
       \draw[redbranch] ({1.95*\j},0)--({1.95*\j},0.48);
       \node[dotv] at ({1.95*\j},0.48) {};
     \fi
     \node[notedegree] at ({1.95*\j},0) {$\numdegree$};
   }
   \node[lab,anchor=west] at (6.65,0) {\note};
  \end{scope}
 }
\end{tikzpicture}
\caption{Illustration of cutting edges from left to right along a shortest path $z_0 z_1 \cdots z_\ell$ of marked vertices, where $\ell = 3$.
The number inside each circle denotes the degree of the corresponding vertex in the body, and short red dashed lines denote remaining marks. After the initial row, each row shows the position after Left's cut and before Right's reply.
On the final cut, both $z_{\ell-1}$ and $z_\ell$ simultaneously attain degree $1$.}
\label{fig:forced-path}
\end{figure}
\end{proof}

%%%%%%%%%%%%%%%%%%%%%%%%%%%%%
\section{If Breaker Wins, then \texorpdfstring{$v(G_0) \leq 0$}{v(G0) ≤ 0}}
\label{sec:breaker}
%%%%%%%%%%%%%%%%%%%%%%%%%%%%%

Fix a winning strategy $\sigma$ for Breaker, represented as a mapping that takes any even-length history $h = (x_1, y_1, \dots, x_t, y_t)$ with $0 \le t < n/2$ and Maker's next move $x \in \unclaimed(h)$ and returns $\sigma(h, x) \in \unclaimed(h) \setminus \{x\}$.
We call an even-length history $h = (x_1, y_1, \dots, x_t, y_t)$ with $0 \le t \le n/2$ a \emph{$\sigma$-consistent history} if $y_r = \sigma((x_1, y_1, \dots, x_{r-1}, y_{r-1}), x_r)$ holds for every $r \in [t]$.

\begin{lemma}
\label{lem:open}
For any $\sigma$-consistent history $h$ and any clause $C_j \in \CC$, if $C_j \cap \blocked(h) = \emptyset$, then $|C_j \cap \unclaimed(h)| \ge 2$.
\end{lemma}
\begin{proof}
If $|C_j \cap \unclaimed(h)| = 0$, then $C_j \subseteq \made(h)$ already holds; if $|C_j \cap \unclaimed(h)| = 1$, then Maker wins on the next turn by claiming the unique remaining variable in $C_j \cap \unclaimed(h)$. Both cases contradict the assumption that $\sigma$ is a winning strategy for Breaker.
\end{proof}

We use $\sigma$ to construct a winning strategy for Right playing second in \BRH{}.
In response to Left's moves, Right updates the structures of the defensive state so that each marked vertex other than $g$ is incident to at least two edges of the body at the start of each of Left's turns, as required by Lemma~\ref{lem:protect}.
Section~\ref{sec:defensive} introduces these structures, and Section~\ref{sec:breaker-strategy} uses them to specify Right's replies.

\subsection{Defensive States}
\label{sec:defensive}

We first introduce a defensive graph, a local structure for protecting marks.
Given an undirected graph $\Gamma$ consisting of blue edges and a vertex subset $S$,
if $(\Gamma,S)$ is a defensive graph, then after an edge deletion Right can remove at most one vertex from $S$ so that each remaining vertex has degree at least two in the updated graph at the start of Left's next turn.

The definition uses only the underlying undirected graph and the set $S$.
In the proof below, $S$ contains the vertices whose marks this graph protects and may also contain unmarked vertices.

\begin{definition}
\label{def:defensive-cactus}
A \emph{defensive graph} is a pair $(\Gamma, S)$ consisting of a finite simple undirected graph $\Gamma = (V(\Gamma), E(\Gamma))$ and a vertex subset $S \subseteq V(\Gamma)$ satisfying the following three conditions:
\begin{enumerate}[label=\textnormal{(C\arabic*)}, leftmargin=3.2em]
  \item\label{cond:cactus-cycles} Every edge of $\Gamma[S]$ belongs to at most one simple cycle of $\Gamma[S]$; that is, every connected component of $\Gamma[S]$ is a cactus.
  \item\label{cond:cactus-degrees} For every $z \in S$, it holds that $\deg_{\Gamma}(z) \in \{2, 3\}$.
  \item\label{cond:cactus-one} Each connected component of $\Gamma[S]$ contains at most one vertex $z \in S$ with $\deg_{\Gamma}(z) = 2$.
\end{enumerate}
\end{definition}

Right maintains a family of pairwise edge-disjoint defensive graphs $\{(\Gamma_x,S_x)\}_{x\in X_{\mathrm{done}}(h)}$ to protect the marks on the vertices in the sets $S_x$.
In addition, for marked vertices in the sets
\begin{align}
  M_{\mathrm{var}}(G,h,(S_x)_x) &\coloneqq \bigl\{u_{x,i} \in V_{\mathrm{mark}}(G) \mid x \in X_{\mathrm{done}}(h),\; u_{x, i} \in U_x \setminus S_x \bigr\},\\
  M_{\mathrm{cl}}(G,h) &\coloneqq \bigl\{c_j \in V_{\mathrm{mark}}(G) \mid C_j \in \CC,\; C_j \cap \blocked(h) \ne \emptyset\bigr\},
\end{align}
Right maintains mappings 
$\mathcal{P}_{\mathrm{var}}\colon M_{\mathrm{var}}\to\binom{E(H)}{2}$ and
$\mathcal{P}_{\mathrm{cl}}\colon M_{\mathrm{cl}}\to\binom{E(H)}{2}$
that directly assign two incident edges of the body $H$ of $G$ to each vertex, with both edges present at the start of each of Left's turns.
The notation $\binom{A}{2}$ denotes the collection of all $2$-element subsets of a set $A$.
Here $(S_x)_x$ is indexed by $x\in X_{\mathrm{done}}(h)$. We write $M_{\mathrm{var}}$ and $M_{\mathrm{cl}}$ when their arguments are clear from context.

The following definition combines the current position $G$, the Maker--Breaker game history $h$, and the defensive structures above into a \emph{defensive state}.

\begin{definition}\label{def:defensive-state}
A \emph{$\sigma$-defensive state}, or simply a \emph{defensive state}, is a $5$-tuple
\begin{align}
  \mathcal{D} = \Bigl(G,\; h,\; \bigl\{(\Gamma_x, S_x)\bigr\}_{x \in X_{\mathrm{done}}(h)},\; \mathcal{P}_{\mathrm{var}},\; \mathcal{P}_{\mathrm{cl}}\Bigr)
\end{align}
satisfying the following conditions.
\begin{enumerate}[label=\textnormal{(D\arabic*)}, leftmargin=3.2em]
  \item\label{state:position} $G$ is a subposition of $G_0$ with body $H=(V(H),E(H))$, and $\vlow(G)=0$.
  \item\label{state:free} $h$ is a $\sigma$-consistent history such that
  \begin{enumerate}[label=\textnormal{(\alph*)}, ref=\theenumi\textnormal{(\alph*)}]
  \item\label{state:free-stalks} $\mathcal{S}(G)=\{(s_x,r_x,t_x)\mid x\in\unclaimed(h)\}$;
  \item\label{state:free-edges} $\Eint{x} \cup \Ecl{x}\subseteq E(H)$ for every $x\in\unclaimed(h)$.
  \end{enumerate}
  \item\label{state:cactus} For every $x\in X_{\mathrm{done}}(h)$, the pair $(\Gamma_x,S_x)$ is a defensive graph with
  \begin{align}
    V(\Gamma_x) &= V_x\cup\{g\}, \label{eq:d3-v} \\
    E(\Gamma_x) &\subseteq \Eint{x}\cap E(H), \label{eq:d3-e} \\
    V_{\mathrm{mark}}(G)\cap(V_x\setminus U_x) &\subseteq S_x\subseteq V_x. \label{eq:d3-s}
  \end{align}
  \item\label{state:var-pair} $\mathcal{P}_{\mathrm{var}}\colon M_{\mathrm{var}}\to\binom{E(H)}{2}$ is a mapping satisfying
  $\mathcal{P}_{\mathrm{var}}(u_{x,i})=\{g u_{x,i},\,u_{x,i}c_{j_i(x)}\}$
  for every $u_{x,i}\in M_{\mathrm{var}}$.

\item\label{state:cl-pair}
  $\mathcal{P}_{\mathrm{cl}}\colon M_{\mathrm{cl}}\to\binom{E(H)}{2}$ is a mapping satisfying the following conditions for every clause $C_j$ for which $c_j$ is marked in $G$.
  \begin{enumerate}[label=\textnormal{(\alph*)}, ref=\theenumi\textnormal{(\alph*)}]
  \item\label{state:blocked-clause} If $C_j\cap\blocked(h) \ne \emptyset$,
  then $\mathcal{P}_{\mathrm{cl}}(c_j)=\{g c_j,\,u_{x,i}c_j\}$ for some $x \in C_j\cap\blocked(h)$ and $i\in[|J_x|]$ with $j_i(x)=j$.
  \item\label{state:free-clause} If $C_j\cap\blocked(h) = \emptyset$, then $g c_j\in E(H)$.
  \end{enumerate}
  
  \item\label{state:disjoint} Over the index set $X_{\mathrm{done}}(h)\sqcup M_{\mathrm{var}}\sqcup M_{\mathrm{cl}}$, the family of edge sets
  \[
    \bigl(E(\Gamma_x)\bigr)_{x\in X_{\mathrm{done}}(h)},\qquad
    \bigl(\mathcal{P}_{\mathrm{var}}(u)\bigr)_{u\in M_{\mathrm{var}}},\qquad
    \bigl(\mathcal{P}_{\mathrm{cl}}(c)\bigr)_{c\in M_{\mathrm{cl}}}
  \]
  is pairwise disjoint.
\end{enumerate}
\end{definition}

Note that~\ref{state:var-pair} and~\ref{state:cl-pair} also require both edges in every pair specified by either mapping to belong to $E(H)$.

The defensive state above guarantees at least two edges of the body incident to each marked vertex other than $g$.

\begin{lemma}\label{lem:defensive-degree}
For any defensive state $\mathcal{D}$, every marked vertex $z \ne g$ satisfies $\deg_H(z) \ge 2$.
\end{lemma}

\begin{proof}
The following cases cover every marked vertex $z \ne g$.
\begin{proofcases}
  \item \emph{$z\in V_x$ with $x\in\unclaimed(h)$.}
  We have
  \begin{align}
  \deg_H(z) \eqlab{A}= \deg_{H_0}(z) \eqlab{B}\ge 2,
  \end{align}
  where
  (A) follows because all edges of $H_0$ incident to $z$ are present in $H$ by~\ref{state:free-edges},
  and (B) follows from~\eqref{eq:init-var-degree}.
  
  \item \emph{$z\in S_x$ with $x\in X_{\mathrm{done}}(h)$.}
  We have
  \begin{align}
  \deg_H(z) \eqlab{A}\ge \deg_{\Gamma_x}(z) \eqlab{B}\ge 2,
  \end{align}
  where
  (A) follows from \eqref{eq:d3-e},
  and (B) follows from~\ref{cond:cactus-degrees}.
  
  \item \emph{$z\in V_x \setminus S_x$ with $x\in X_{\mathrm{done}}(h)$.}
  By \eqref{eq:d3-s} and the definition of $M_{\mathrm{var}}$, we have $z \in M_{\mathrm{var}}$,
  so that $\mathcal{P}_{\mathrm{var}}(z)$ gives two distinct edges of $H$ incident to $z$.
  
  \item \emph{$z = c_j\in V_{\mathrm{cl}}$ with $C_j\cap\blocked(h) \ne \emptyset$.}
  By~\ref{state:blocked-clause}, the set $\mathcal{P}_{\mathrm{cl}}(z)$ contains two distinct edges of $H$ incident to $z$.
  
  \item \emph{$z = c_j\in V_{\mathrm{cl}}$ with $C_j\cap\blocked(h) = \emptyset$.}
	Lemma~\ref{lem:open} gives an unclaimed variable $x \in \unclaimed(h)$ in $C_j$.
	By~\ref{state:free-edges} and~\ref{state:free-clause}, the two edges $u_{x,i}c_j$ and $gc_j$ are present in $H$, where $j = j_i(x)$.
\end{proofcases}
\end{proof}
By Lemmas~\ref{lem:defensive-degree}, \ref{lem:dom}, and~\ref{lem:protect},
if $G$ is the position of a defensive state and $G^e$ is a maximum-value Left option with $e \in E(H)$, then $\Eblue(G^e) = \Eblue(G) \setminus \{e\}$ and $\mathcal{M}(G^e) = \mathcal{M}(G)$, and in particular $\mathcal{S}(G^e) = \mathcal{S}(G)$ since no blue stalk tip is dropped.

\subsection{Proof that a Breaker win implies \texorpdfstring{$v(G_0) \leq 0$}{v(G0) ≤ 0}}
\label{sec:breaker-strategy}

We now state and prove the main proposition of this section.
For the initial position $G_0$, take the empty history $h_0=()$.
This gives a defensive state $\mathcal{D}_0$.
Indeed, \eqref{eq:balanced} and the construction give~\ref{state:position}--\ref{state:free}, and~\ref{state:free-clause} holds because $g c_j\in E(H_0)$ for every $C_j\in\CC$.
The other requirements are vacuous since $X_{\mathrm{done}}(h_0) = M_{\mathrm{var}} = M_{\mathrm{cl}} = \emptyset$.
Applying the following proposition to $\mathcal{D}_0$ yields $v(G_0)\le 0$ whenever Breaker has a winning strategy.

\begin{proposition}
\label{prop:breaker}
If $\mathcal{D} = (G, h, \{(\Gamma_x, S_x)\}_{x \in X_{\mathrm{done}}(h)}, \mathcal{P}_{\mathrm{var}}, \mathcal{P}_{\mathrm{cl}})$ is a $\sigma$-defensive state, then $v(G) \le 0$.
\end{proposition}

\begin{proof}
We proceed by strong induction on $\edgecount{G}$.
If $\Eblue(G) = \emptyset$, then Left has no legal move and $v(G) \le 0$.
Otherwise, choose $e \in \Eblue(G)$ such that $G^L \coloneqq G^e$ has maximum game value among all Left options of $G$.
By Lemma~\ref{lem:dom}, $\Eblue(G^L) = \Eblue(G) \setminus \{e\}$.
The move falls into one of three cases treated in Sections~\ref{sec:case-stalk}--\ref{sec:case-other}.
\begin{proofcases}
  \item \emph{$e$ is the tip of the stalk for some $x \in X$.} 
  By~\ref{state:free-stalks}, we have $x \in \unclaimed(h)$.
  By Lemma~\ref{lem:case-stalk} in Section~\ref{sec:case-stalk}, there exist a Right option $G^{LR}$ of $G^L$ and a $\sigma$-defensive state $\mathcal{D}'$ for $G^{LR}$ with $\edgecount{G^{LR}} < \edgecount{G}$.
    By the induction hypothesis, $v(G^{LR}) \le 0$.
  
  \item \emph{$e\in\Eint{x}\cup\Ecl{x}$ for some $x \in \unclaimed(h)$.}
  By Lemma~\ref{lem:case-unclaimed} in Section~\ref{sec:case-unclaimed}, there exist a Right option $G^{LR}$ of $G^L$ and a $\sigma$-defensive state $\widehat{\mathcal{D}}$ for some position $\widehat{G}$ such that $v(G^{LR}) < v(\widehat{G})$ and $\edgecount{\widehat{G}} < \edgecount{G}$.
    By the induction hypothesis, $v(\widehat{G}) \le 0$, and hence $v(G^{LR}) < v(\widehat{G}) \le 0$.
  
  \item \emph{$e \in \Eclground \cup \bigcup_{x \in X_{\mathrm{done}}(h)} (\Eint{x} \cup \Ecl{x}) $.}
  By Lemma~\ref{lem:case-other} in Section~\ref{sec:case-other}, there exist a Right option $G^{LR}$ of $G^L$ and a $\sigma$-defensive state $\mathcal{D}'$ for $G^{LR}$ with $\edgecount{G^{LR}} < \edgecount{G}$.
    By the induction hypothesis, $v(G^{LR}) \le 0$.
\end{proofcases}
 In each case, we have $v(G^L) < v(G^{LR})\le 0$ by~\eqref{eq:monotone}.
 Since $G^L$ had maximum value, every Left option of $G$ is negative and $v(G)\le 0$.
\end{proof}

\subsubsection{Case~1. Cutting a Stalk Tip of an Unclaimed Variable}
\label{sec:case-stalk}

In this case, Left's cut corresponds to Maker's claim of $x$, as described in Section~\ref{sec:reduction-outline}. Right cuts the base of the stalk for $y=\sigma(h,x)$ and updates the history and the defensive state.

\begin{lemma}
\label{lem:case-stalk}
Suppose that $\mathcal{D} = (G, h, \{(\Gamma_z, S_z)\}_{z \in X_{\mathrm{done}}(h)}, \mathcal{P}_{\mathrm{var}}, \mathcal{P}_{\mathrm{cl}})$ is a $\sigma$-defensive state.
Let
\begin{alignat}{2}
  e_L &= r_x t_x \quad\text{for some } x \in \unclaimed(h), &
  \qquad G^L &\coloneqq G^{e_L},\\
  e_R &= s_y r_y \quad\text{for } y \coloneqq \sigma(h,x) \in \unclaimed(h)\setminus\{x\}, &
  \qquad G^{LR} &\coloneqq (G^L)^{e_R}.
\end{alignat}
Then there exists a $\sigma$-defensive state $\mathcal{D}' = (G^{LR}, h', \{(\Gamma'_z, S'_z)\}_{z \in X_{\mathrm{done}}(h')}, \mathcal{P}'_{\mathrm{var}}, \mathcal{P}'_{\mathrm{cl}})$ with $h' = (h, x, y)$ and $\edgecount{G^{LR}} < \edgecount{G}$.
\end{lemma}

\begin{figure}[!htbp]
\centering
\begin{tikzpicture}[x=0.92cm,y=0.70cm]
 \begin{scope}
  \node[figtitle,anchor=south] at (2.6,2.20) {$S'_x = V_x \setminus U_x$};
  \profilegraph{1}{0}{0}{x}{0}
 \end{scope}
 \begin{scope}[shift={(7.40,0)}]
  \node[figtitle,anchor=south] at (2.6,2.20) {$S'_y=V_y\setminus\{s_y\}$};
  \profilegraph{0}{1}{1}{y}{1}
 \end{scope}
\end{tikzpicture}
\caption{The defensive graphs in Lemma~\ref{lem:case-stalk} for two variables occurring in two clauses each. The panels show $(\Gamma'_x,S'_x)$ on the left and $(\Gamma'_y,S'_y)$ on the right. For $z=x,y$, the solid edges form $E(\Gamma'_z[S'_z])$ and the dashed edges form $E(\Gamma'_z)\setminus E(\Gamma'_z[S'_z])$. Every filled diamond represents the same ground vertex $g$.}
\label{fig:profiles}
\end{figure}
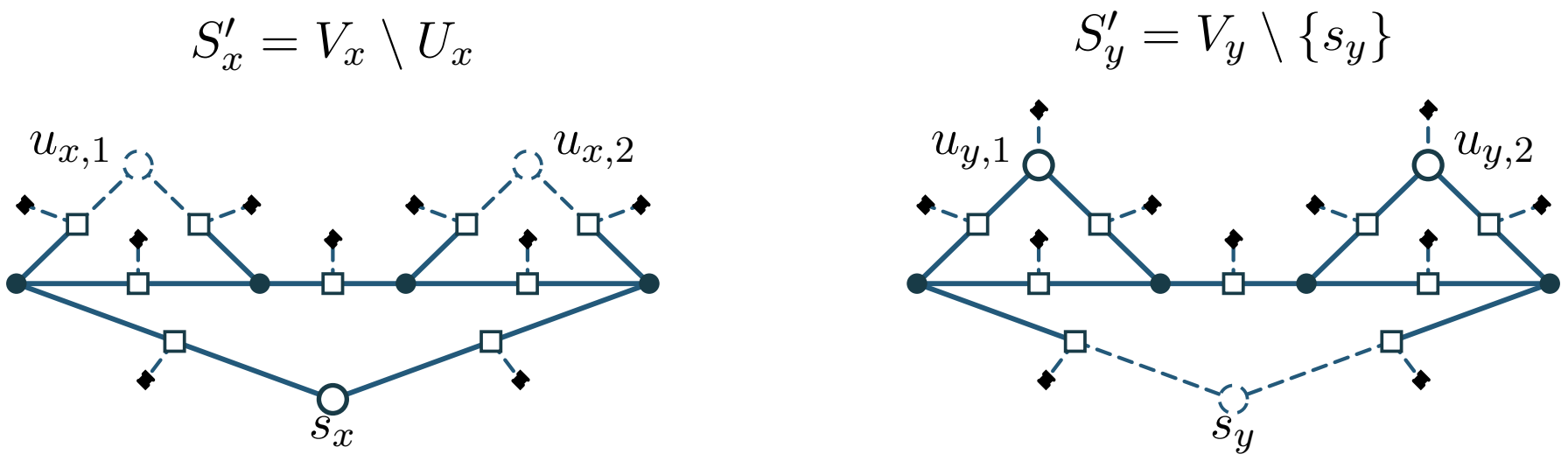

\begin{proof}
By~\ref{state:free-stalks}, both $(s_x, r_x, t_x)$ and $(s_y, r_y, t_y)$ belong to $\mathcal{S}(G)$.
Cutting $r_x t_x$ converts $(s_x, r_x, t_x)$ into the mark $(s_x, r_x)$ on $s_x$, and cutting $s_y r_y$ removes $(s_y, r_y, t_y)$, leaving the body $H$ and all other branches unchanged.
Thus 
\begin{align}
|\mathcal{M}(G^{LR})|=|\mathcal{M}(G)|+1, \quad
|\mathcal{S}(G^{LR})|=|\mathcal{S}(G)|-2, \label{eq:6iv3nnl36i5l}
\end{align}
so $\edgecount{G^{LR}}=\edgecount{G}-3<\edgecount{G}$.

We construct a new defensive state $\mathcal{D}'$ for $G^{LR}$ and $h' \coloneqq (h, x, y)$ as follows.
We obtain the new family $\{(\Gamma'_z, S'_z)\}_{z \in X_{\mathrm{done}}(h')}$ by defining $(\Gamma'_x, S'_x)$ and $(\Gamma'_y, S'_y)$ below and adding them to the existing family $\{(\Gamma_z, S_z)\}_{z \in X_{\mathrm{done}}(h)}$.
The map $\mathcal{P}'_{\mathrm{var}}$ extends $\mathcal{P}_{\mathrm{var}}$ to the marked vertices in $U_x$ by the formula below.
\begin{itemize}
  \item \emph{$x$ claimed by Maker:} 
  Define the defensive graph $(\Gamma'_x, S'_x)$ by
  \begin{align}
  V(\Gamma'_x) \coloneqq V_x \cup \{g\}, \qquad
  E(\Gamma'_x) \coloneqq \Eint{x} \setminus \{g u_{x,i} \mid u_{x, i} \in U_x\}, \qquad
  S'_x \coloneqq V_x \setminus U_x. 
  \end{align}
  For each $u_{x,i} \in U_x$ marked in $G^{LR}$, set
  \begin{align}
  \mathcal{P}'_{\mathrm{var}}(u_{x,i}) \coloneqq \{g u_{x,i}, u_{x,i} c_{j_i(x)}\}. \label{eq:hs9n6yliwwi3}
  \end{align}
  The pair $(\Gamma'_x, S'_x)$ is indeed a defensive graph: $\Gamma'_x[S'_x]$ is a cactus consisting of one cycle through $s_x$ with pendant edges, as shown on the left in Figure~\ref{fig:profiles}, with $\deg_{\Gamma'_x}(s_x) = 2$ and $\deg_{\Gamma'_x}(z) = 3$ for all $z \in S'_x \setminus \{s_x\}$.
  
  \item \emph{$y$ claimed by Breaker:}
  Define the defensive graph $(\Gamma'_y, S'_y)$ by
  \begin{align}
   V(\Gamma'_y) \coloneqq V_y \cup \{g\}, \quad
   E(\Gamma'_y) \coloneqq \Eint{y}, \quad
   S'_y \coloneqq V_y \setminus \{s_y\}.
  \end{align}
  The pair $(\Gamma'_y, S'_y)$ is indeed a defensive graph:
    $\Gamma'_y[S'_y]$ forms a cactus whose $6$-cycles are joined in a chain, as shown on the right in Figure~\ref{fig:profiles}, with $\deg_{\Gamma'_y}(z) = 3$ for every $z \in S'_y$.
\end{itemize}
    
The map $\mathcal{P}'_{\mathrm{cl}}$ extends $\mathcal{P}_{\mathrm{cl}}$ to the marked vertices $c_j$ for which $y$ is the first variable of $C_j$ claimed by Breaker.
\begin{itemize}
  \item \emph{Clause updates:}
  For each $j \in J_y$ with $C_j \cap \blocked(h) = \emptyset$ and $c_j$ marked in $G^{LR}$, set
  \begin{align}
  \mathcal{P}'_{\mathrm{cl}}(c_j) \coloneqq \{g c_j, u_{y,i} c_j\},
  \end{align}
  where $j = j_i(y)$.
\end{itemize}

We now verify that $\mathcal{D}'$ is indeed a defensive state.
\begin{itemize}
\item [\ref{state:position}]
The cuts yield a subposition of $G_0$ with the same body as $G$. By~\eqref{eq:6iv3nnl36i5l}, one mark is gained and two stalks are lost, so $\vlow(G^{LR})=\vlow(G)=0$.

\item[\ref{state:free}] 
Since $y=\sigma(h,x)$, the extended history $h'$ is $\sigma$-consistent. By definition of $h'$, the remaining stalks correspond exactly to $\unclaimed(h')$, giving~\ref{state:free-stalks}.
By definition of $G^{LR}$, the body of $G^{LR}$ is the same as that of $G$, giving~\ref{state:free-edges}.

\item[\ref{state:cactus}]
The definitions of $V(\Gamma'_x)$ and $V(\Gamma'_y)$ give~\eqref{eq:d3-v}.
By definition, we have $E(\Gamma'_x) \subseteq \Eint{x}$ and  $E(\Gamma'_y) \subseteq \Eint{y}$,
and both edge sets are contained in $E(H)$ by~\ref{state:free-edges} before the moves, giving~\eqref{eq:d3-e}. 
Since $s_y$ is unmarked, the sets $S'_x$ and $S'_y$ contain the marked vertices required by~\eqref{eq:d3-s}.

\item[\ref{state:var-pair}]
For each $u_{x,i}$ newly included in the domain of $\mathcal{P}'_{\mathrm{var}}$, both edges in~\eqref{eq:hs9n6yliwwi3} are present by~\ref{state:free-edges} before the moves.
 
\item[\ref{state:cl-pair}]
For each $c_j$ newly included in the domain of $\mathcal{P}'_{\mathrm{cl}}$, 
the edges $u_{y, i}c_j$ and $gc_j$ are present in $H$ by~\ref{state:free-edges} and~\ref{state:free-clause} before the moves since $C_j \cap \blocked(h) = \emptyset$ and $y \in \unclaimed(h)$. This shows~\ref{state:blocked-clause}.
By definition of $G^{LR}$, the body of $G^{LR}$ is the same as that of $G$, giving~\ref{state:free-clause}.

\item [\ref{state:disjoint}] 
Before the moves, no set in~\ref{state:disjoint} contained an edge incident to $V_x\cup V_y$, since $x,y\in\unclaimed(h)$. For each newly included $u=u_{x,i}$, the edge $gu$ lies outside $E(\Gamma'_x)$, and $uc_{j_i(x)}$ lies outside every $E(\Gamma'_z)$. For each new $c_j$ in the domain of $\mathcal{P}'_{\mathrm{cl}}$, its edge $u_{y,i}c_j$ occurs in no value of $\mathcal{P}'_{\mathrm{var}}$, since $U_y\subseteq S'_y$. Its other edge $gc_j$ can occur only in $\mathcal{P}'_{\mathrm{cl}}(c_j)$. Distinct occurrences and distinct clauses give distinct edges, as required.
\end{itemize}
\end{proof}

\subsubsection{Case~2. Cutting an Edge of the Body for an Unclaimed Variable}
\label{sec:case-unclaimed}

Here, Right still responds according to Breaker's strategy $\sigma$, and we compare the resulting position with a higher-valued Right option in which the stalk of the attacked variable is also removed.

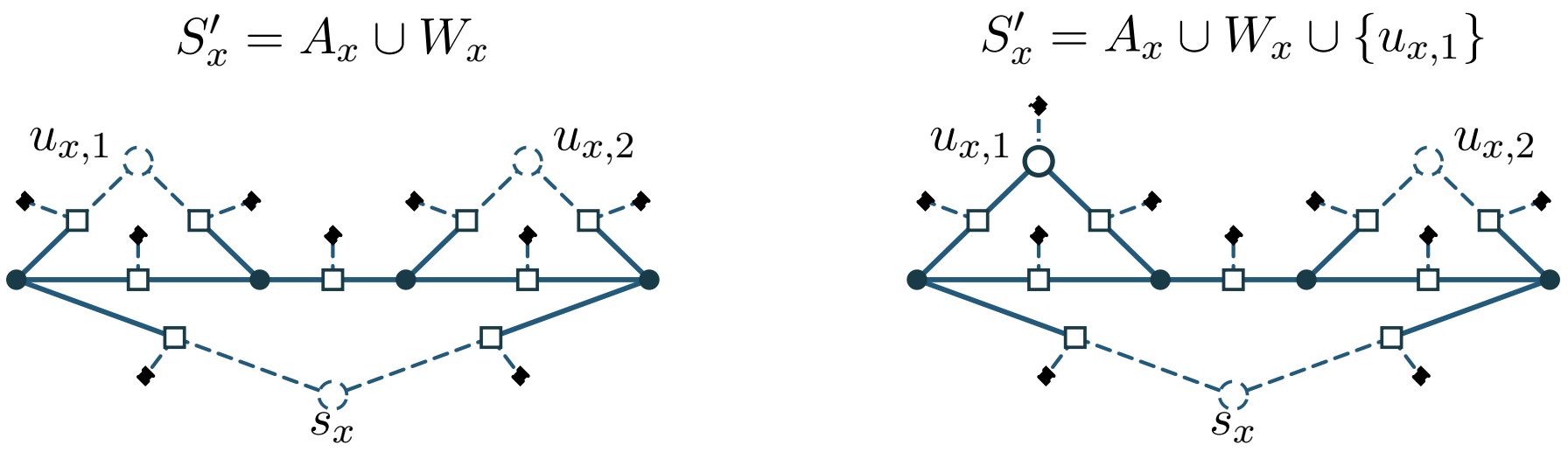
\begin{figure}[!htbp]
\centering
\begin{tikzpicture}[x=0.92cm,y=0.70cm]
 \begin{scope}
  \node[figtitle,anchor=south] at (2.6,2.20) {$S'_x=A_x\cup W_x$};
  \profilegraph{0}{0}{0}{x}{0}
 \end{scope}
 \begin{scope}[shift={(7.40,0)}]
  \node[figtitle,anchor=south] at (2.6,2.20) {$S'_x=A_x\cup W_x\cup\{u_{x,1}\}$};
  \profilegraph{0}{1}{0}{x}{2}
 \end{scope}
\end{tikzpicture}
\caption{The two cases of Lemma~\ref{lem:case-unclaimed} when $x$ occurs in two clauses. 
In the left panel (Case~\ref{case:unclaimed-other}), the solid edges form the forest $H[S'_x]$. 
The displayed edge set is $\Eint{x}\setminus\{gu:u\in U_x\}$. 
Deleting the chosen edge $e$ gives $\Gamma'_x$. 
In the right panel (Case~\ref{case:unclaimed-occurrence} with $u=u_{x,1}$), the solid edges form $\Gamma'_x[S'_x]$. 
The blue dash-dotted edge $gu_{x,1}$ is present exactly when Left cuts $u_{x,1}c_{j_1(x)}$. 
In both panels the filled diamonds represent $g$.}
\label{fig:profiles-unclaimed}
\end{figure}

\begin{lemma}
\label{lem:case-unclaimed}
Suppose that $\mathcal{D} = (G, h, \{(\Gamma_z, S_z)\}_{z \in X_{\mathrm{done}}(h)}, \mathcal{P}_{\mathrm{var}}, \mathcal{P}_{\mathrm{cl}})$ is a $\sigma$-defensive state.
Let $e \in \Eint{x} \cup \Ecl{x}$ for some $x \in \unclaimed(h)$, and suppose $G^L \coloneqq G^e$ satisfies $\Eblue(G^L) = \Eblue(G) \setminus \{e\}$.
Then there exist a Right option $G^{LR}$ of $G^L$ and a $\sigma$-defensive state $\widehat{\mathcal{D}} = (\widehat{G}, h', \{(\Gamma'_z, S'_z)\}_{z \in X_{\mathrm{done}}(h')}, \mathcal{P}'_{\mathrm{var}}, \mathcal{P}'_{\mathrm{cl}})$ with $h'=(h,x,\sigma(h,x))$ such that
\[
  v(G^{LR}) < v(\widehat{G}) \quad \text{and} \quad \edgecount{\widehat{G}} < \edgecount{G}.
\]
\end{lemma}
\begin{proof}
By Lemmas~\ref{lem:defensive-degree} and~\ref{lem:protect}, the cut of $e$ drops no marks, and every stalk survives since $\Eblue(G^L) = \Eblue(G) \setminus \{e\}$.

Treat the cut as Maker's claim of $x$, and put $y \coloneqq \sigma(h,x)$.
Right cuts the base of the stalk at $s_y$ to reach $G^{LR}$.
Let $\widehat{G}$ be the Right option of $G^{LR}$ obtained by
cutting the base at $s_x$ in $G^{LR}$.
Then $\edgecount{\widehat{G}} = \edgecount{G} - 5 < \edgecount{G}$ and $v(G^{LR})<v(\widehat{G})$ by~\eqref{eq:monotone}. 

We construct a defensive state for $\widehat{G}$ and $h' \coloneqq (h,x,y)$ as follows.
We obtain the new family $\{(\Gamma'_z, S'_z)\}_{z \in X_{\mathrm{done}}(h')}$ by defining $(\Gamma'_x, S'_x)$ and $(\Gamma'_y, S'_y)$ below and adding them to the existing family $\{(\Gamma_z, S_z)\}_{z \in X_{\mathrm{done}}(h)}$.
The map $\mathcal{P}'_{\mathrm{var}}$ extends $\mathcal{P}_{\mathrm{var}}$ to the marked vertices in $U_x\setminus S'_x$ as specified below.

\begin{itemize}
\item Define the defensive graph $(\Gamma'_x, S'_x)$ as follows.

\begin{proofcases}
  \item\label{case:unclaimed-other}
  \emph{ $e \not\in \{gu_{x, i}, u_{x, i}c_{j_i(x)} \mid u_{x, i} \in U_x\}$.} Then
  \begin{align}
  V(\Gamma'_x) \coloneqq V_x\cup\{g\},\quad
  S'_x \coloneqq A_x\cup W_x, \quad
  E(\Gamma'_x) \coloneqq (\Eint{x} \setminus \{e\}) \setminus \{gu_{x, i} \mid u_{x, i} \in U_x\}.
  \end{align}
  For each $u_{x,i} \in U_x$ marked in $\widehat{G}$, set
  \begin{align}
	  \mathcal{P}'_{\mathrm{var}}(u_{x,i}) \coloneqq \{g u_{x,i}, u_{x,i} c_{j_i(x)}\}.
  \end{align}
  To verify that $(\Gamma'_x, S'_x)$ is indeed a defensive graph, observe that
$E(\Gamma'_x[S'_x])=E(H[S'_x]) \setminus \{e\}$. The graph $H[S'_x]$ is a forest, as shown on the left in Figure~\ref{fig:profiles-unclaimed}. Before $e$ is removed, every vertex of $S'_x$ has degree $3$ in the graph with edge set $\Eint{x} \setminus \{gu \mid u\in U_x\}$.
    Hence, if $e$ has both endpoints in $S'_x$, they lie in different components of the forest after the cut of $e$. Otherwise, the degree of at most one vertex of $S'_x$ decreases.
    Thus each component has at most one vertex of degree $2$ in $\Gamma'_x$.
 
  \item\label{case:unclaimed-occurrence}
  \emph{$e\in\{gu,uc_{j_{i}(x)}\}$, where $u=u_{x,i}$ for some $i \in[|J_x|]$.}
  Then
  \begin{align}
    &V(\Gamma'_x) \coloneqq V_x\cup\{g\},\quad
    S'_x \coloneqq A_x \cup W_x \cup \{u\}, \notag\\
    &E(\Gamma'_x) \coloneqq (\Eint{x} \setminus \{e\}) \setminus \{gu_{x,k} \mid u_{x,k} \in U_x \setminus S'_x\}.
    \end{align}
    For each $u_{x,k} \in U_x \setminus S'_x$ marked in $\widehat{G}$, set
    \begin{align}
    \mathcal{P}'_{\mathrm{var}}(u_{x,k}) \coloneqq \{g u_{x,k}, u_{x,k} c_{j_k(x)}\}.
    \end{align}
  To verify that $(\Gamma'_x, S'_x)$ is indeed a defensive graph, observe that
$\Gamma'_x[S'_x]=H[S'_x]$, since $e$ has an endpoint outside $S'_x$. This is a cactus with a single $6$-cycle, as shown on the right in Figure~\ref{fig:profiles-unclaimed}. By the definition of $E(\Gamma'_x)$, every vertex of $S'_x$ has degree $3$ in $\Gamma'_x$, except that $u$ has degree $2$ if $e=gu$.
\end{proofcases}

\item Define $(\Gamma'_y, S'_y)$ in the same way as in the proof of Lemma~\ref{lem:case-stalk}.
\end{itemize}

Furthermore, we define $\mathcal{P}'_{\mathrm{cl}}$ in the same way as in the proof of Lemma~\ref{lem:case-stalk}.

We now verify that $\widehat{\mathcal{D}}$ is indeed a defensive state.
\begin{itemize}
\item[\ref{state:position}] In $\widehat{G}$ exactly one edge of the body and two stalks have been lost from $G$. Thus $\vlow(\widehat{G})=0$.

\item[\ref{state:free}] 
Since $y=\sigma(h,x)$, the extended history $h'$ is $\sigma$-consistent. By definition of $h'$, the remaining stalks correspond exactly to $\unclaimed(h')$, giving~\ref{state:free-stalks}.
For every $z\in\unclaimed(h')=\unclaimed(h)\setminus\{x,y\}$, the sets $\Eint{z}\cup\Ecl{z}$ and $\Eint{x}\cup\Ecl{x}$ are disjoint. Hence all edges required for $z$ by~\ref{state:free-edges} survive the cut of $e$.

\item[\ref{state:cactus}] 
The definitions of $V(\Gamma'_x)$ and $V(\Gamma'_y)$ give~\eqref{eq:d3-v}.
The body of $\widehat G$ has edge set $E(H)\setminus\{e\}$. By~\ref{state:free-edges} before the moves, this set contains $\Eint{x}\setminus\{e\}$ and $\Eint{y}$, hence also $E(\Gamma'_x)$ and $E(\Gamma'_y)$, as required by~\eqref{eq:d3-e}.
Since $s_x$ and $s_y$ are unmarked, the sets $S'_x$ and $S'_y$ contain the marked vertices required by~\eqref{eq:d3-s}.

\item[\ref{state:var-pair}]
If $e$ is one of the two edges $gu_{x,i}$ and $u_{x,i}c_{j_i(x)}$,
then Case~\ref{case:unclaimed-occurrence} puts $u_{x,i}$ in $S'_x$, so that $u_{x, i} \not\in M_{\mathrm{var}}(\widehat G, h', (S'_z)_z)$.

\item[\ref{state:cl-pair}]
We verify condition~\ref{state:blocked-clause} as follows.
\begin{itemize}
\item For each newly blocked clause $C_j$ whose vertex $c_j$ is marked, choose $i$ with $j=j_i(y)$. The edges $u_{y,i}c_j$ and $gc_j$ were present by~\ref{state:free-edges} and~\ref{state:free-clause}, respectively. Both survive the cut of $e\in\Eint{x}\cup\Ecl{x}$ since $y\ne x$.
\item For every existing $c_k\in M_{\mathrm{cl}}$, both edges in $\mathcal{P}_{\mathrm{cl}}(c_k)$ are different from $e$ and survive since one is $gc_k$ and the other joins $c_k$ to a vertex in $U_z$ for $z \not\in \unclaimed(h)$. 
\end{itemize}
By definition of $\widehat G$, the body of $\widehat G$ retains every edge $gc_j$ whose presence in $G$ is guaranteed by~\ref{state:free-clause}, giving~\ref{state:free-clause}.

\item[\ref{state:disjoint}]
For each newly included $u=u_{x,i}\in U_x\setminus S'_x$,
we have $gu\notin E(\Gamma'_x)$, and $uc_{j_i(x)}$ lies outside every $E(\Gamma'_z)$.
For each new $c_j$ in the domain of $\mathcal{P}'_{\mathrm{cl}}$, its two edges are $gc_j$ and $u_{y,i}c_j$ with $u_{y,i}\in S'_y$. Thus the argument for~\ref{state:disjoint} in Lemma~\ref{lem:case-stalk} applies.
\end{itemize}
\end{proof}

\subsubsection{Case~3. Cutting Any Other Edge of the Body}
\label{sec:case-other}

The sets $E(\Gamma_z)$ for $z\in X_{\mathrm{done}}(h)$ and the values of $\mathcal{P}_{\mathrm{var}}$ and $\mathcal{P}_{\mathrm{cl}}$ guide Right's choice of a mark to cut.
To show how Right protects the marks on vertices of $S_x$, we first analyze an auxiliary game on $(\Gamma_x,S_x)$.

A position in this auxiliary game is a pair $(\Gamma, S)$ consisting of a finite simple undirected graph $\Gamma = (V(\Gamma), E(\Gamma))$ and a subset $S \subseteq V(\Gamma)$.
Left's move consists of deleting any single edge $e \in E(\Gamma)$ to obtain $\Gamma - e$, and Right's move consists of either removing any single vertex $z \in S$ from $S$ or passing.
Left wins if some vertex $z \in S$ satisfies $\deg_{\Gamma}(z) = 0$ initially or immediately after an edge deletion. Right wins when $S = \emptyset$.
Note that when Right removes a vertex from $S$, the vertex and its incident edges in $\Gamma$ itself are not deleted.

\begin{lemma}
\label{lem:cactus}
Let $(\Gamma, S)$ be a position of the auxiliary game with Left to move, and suppose it is a defensive graph as in Definition~\ref{def:defensive-cactus}.
Then Right can maintain conditions~\ref{cond:cactus-cycles}--\ref{cond:cactus-one} at the start of every subsequent Left turn and thus win the auxiliary game.
\end{lemma}
\begin{proof}
Suppose Left deletes an edge $uv \in E(\Gamma)$, moving to $\Gamma' \coloneqq \Gamma - uv$.
By condition~\ref{cond:cactus-degrees}, every $z \in S$ satisfies $\deg_{\Gamma'}(z) \ge 1$, so Left does not win immediately.
Moreover, neither Left's nor Right's move can violate condition~\ref{cond:cactus-cycles} since for any $S' \subseteq S$ the graph $\Gamma'[S']$ is a subgraph of $\Gamma[S]$.
Below, we specify Right's response $S' \subseteq S$ preserving~\ref{cond:cactus-degrees} and~\ref{cond:cactus-one}.

\begin{proofcases}
\item \emph{$|S \cap \{u, v\}| = 0$.} Right passes, setting $S' \coloneqq S$.

\item \emph{$|S \cap \{u, v\}| = 1$.} Right removes the unique vertex in $S \cap \{u, v\}$ from $S$.

\item \emph{$|S \cap \{u, v\}| = 2$ and $\min\{\deg_{\Gamma}(u), \deg_{\Gamma}(v)\} = 2$.}
Without loss of generality, assume $\deg_{\Gamma}(u) = 2$.
Since $u$ and $v$ lie in the same connected component of $\Gamma[S]$, condition~\ref{cond:cactus-one} implies that $\deg_{\Gamma}(v) = 3$ and that $u$ is the unique vertex of degree $2$ in that component.
Setting $S' \coloneqq S \setminus \{u\}$ yields $\deg_{\Gamma'}(v) = 2$ and preserves~\ref{cond:cactus-degrees} and~\ref{cond:cactus-one}.

\item \emph{$|S \cap \{u, v\}| = 2$ and $\min\{\deg_{\Gamma}(u), \deg_{\Gamma}(v)\} = 3$.}
After the cut, $\deg_{\Gamma'}(u) = \deg_{\Gamma'}(v) = 2$, while $\deg_{\Gamma'}(z) = \deg_{\Gamma}(z)$ for every $z \in S \setminus \{u, v\}$.
If the connected component of $\Gamma[S]$ containing $u$ and $v$ has no vertex $z \in S \setminus \{u, v\}$ with $\deg_{\Gamma}(z) = 2$, Right sets $S' \coloneqq S \setminus \{u\}$.
Now suppose there is a vertex $z \in S \setminus \{u, v\}$ with $\deg_{\Gamma}(z) = 2$ in the same connected component of $\Gamma[S]$; by~\ref{cond:cactus-one}, this vertex $z$ is unique.
\begin{proofcases}
  \item \emph{$uv$ is a bridge of $\Gamma[S]$.} $u$ and $v$ lie in different connected components of $\Gamma'[S]$, so setting $S' \coloneqq S \setminus \{z\}$ removes the old degree-$2$ vertex. Each component of $\Gamma'[S']$ then has at most one vertex of degree $2$ in $\Gamma'$, preserving~\ref{cond:cactus-degrees} and~\ref{cond:cactus-one}.
  \item \emph{$uv$ is not a bridge of $\Gamma[S]$.} There is a simple $u$--$v$ path $\pi$ in $\Gamma'[S] = \Gamma[S] - uv$.
  By condition~\ref{cond:cactus-cycles}, $\pi$ is the unique simple $u$--$v$ path in $\Gamma'[S]$, because two such paths would place $uv$ on two distinct simple cycles of $\Gamma[S]$.

  If $z \in V(\pi)$, then deleting $z$ from $\Gamma'[S]$ separates $u$ and $v$ in $\Gamma'[S\setminus\{z\}]$ by the uniqueness of $\pi$, so setting $S' \coloneqq S \setminus \{z\}$ preserves all three conditions.

  If $z \notin V(\pi)$, let $D_z$ be the connected component of $z$ in $\Gamma'[S \setminus V(\pi)]$.
  Since $u, v, z$ lie in the same connected component of $\Gamma'[S]$,
  the connected component $D_z$ is adjacent to a vertex of $\pi$ (i.e., there exist $x \in V(D_z)$ and $y \in V(\pi)$ such that $xy \in E(\Gamma'[S])$).
  If $D_z$ were adjacent in $\Gamma'[S]$ to two distinct vertices of $\pi$, then $\Gamma'[S]$ would contain another simple $u$--$v$ path passing through $D_z$, contradicting the uniqueness of $\pi$.
  Hence there is a unique vertex $w \in V(\pi)$ adjacent to $D_z$ in $\Gamma'[S]$.
  Setting $S' \coloneqq S \setminus \{w\}$ disconnects $D_z$, and hence $z$, from $V(\pi) \setminus \{w\}$.
  Furthermore, if $w \notin \{u, v\}$, then $u$ and $v$ are separated in $\Gamma'[S']$ by the uniqueness of $\pi$, whereas if $w \in \{u, v\}$, then that endpoint itself is removed from $S$.
\end{proofcases}
\end{proofcases}
\end{proof}

Using Lemma~\ref{lem:cactus} together with the disjointness condition~\ref{state:disjoint}, we can now establish Case~3 of Proposition~\ref{prop:breaker}.

\begin{lemma}
\label{lem:case-other}
Let $\mathcal{D}$ be a $\sigma$-defensive state with position $G$, body $H$, and history $h$.
Let $e\in E(H)$ belong to $\Eclground$ or to $\Eint{x} \cup \Ecl{x}$ for some $x\in X_{\mathrm{done}}(h)$.
Suppose $G^L \coloneqq G^e$ satisfies $\Eblue(G^L) = \Eblue(G) \setminus \{e\}$.
Then there exist a Right option $G^{LR}$ of $G^L$ and a $\sigma$-defensive state $\mathcal{D}'$ for $G^{LR}$ with $\edgecount{G^{LR}} < \edgecount{G}$.
\end{lemma}
\begin{proof}
By Lemmas~\ref{lem:defensive-degree} and~\ref{lem:protect}, cutting $e$ drops no marks, so $\mathcal{M}(G^L) = \mathcal{M}(G)$. Likewise, $\mathcal{S}(G^L) = \mathcal{S}(G)$ follows from the assumption $\Eblue(G^L) = \Eblue(G) \setminus \{e\}$. 

We define $\mathcal{D}' = (G^{LR}, h', \{(\Gamma'_x, S'_x)\}_{x \in X_{\mathrm{done}}(h')}, \mathcal{P}'_{\mathrm{var}}, \mathcal{P}'_{\mathrm{cl}})$
with $h' \coloneqq h$.
We determine Right's reply $G^{LR}$ and $(\Gamma'_x, S'_x)$ for $x \in X_{\mathrm{done}}(h')$ as follows.
Because $e$ belongs to at most one of the indicated edge sets in~\ref{state:disjoint}, the following three cases are disjoint and exhaustive.
\begin{proofcases}
  \item\label{case:other-graph} \emph{$e \in E(\Gamma_{x})$ for some $x \in X_{\mathrm{done}}(h)$.} Set
  \begin{align}
  V(\Gamma'_{x}) \coloneqq V(\Gamma_{x}), \quad E(\Gamma'_{x}) \coloneqq E(\Gamma_{x}) \setminus \{e\},
  \end{align}
  and set $(\Gamma'_{x'}, S'_{x'}) \coloneqq (\Gamma_{x'}, S_{x'})$ for all $x' \ne x$.
  If $S_x=\emptyset$, then set $S'_x=\emptyset$ since the auxiliary game has already ended.
  Otherwise, choose $S'_x$ according to Lemma~\ref{lem:cactus}.
  Then $G^{LR}$ is defined as follows.
  \begin{itemize}
  \item If $S'_{x} = S_{x} \setminus \{z\}$ for some $z \in S_{x}$ marked in $G$,
  then let $G^{LR}$ be the position obtained when Right cuts the mark on $z$.
  \item If $S_x=\emptyset$, or if Right passes in the auxiliary game or removes an already unmarked vertex from $S_x$, then let $G^{LR}$ be the position obtained when Right cuts any remaining mark.
  \end{itemize}
  
  \item\label{case:other-pair} \emph{$e \in \mathcal{P}_{\mathrm{var}}(z)$ for some $z \in M_{\mathrm{var}}$ or $e \in \mathcal{P}_{\mathrm{cl}}(z)$ for some $z \in M_{\mathrm{cl}}$.}
  Keep $(\Gamma'_x, S'_x) \coloneqq (\Gamma_x, S_x)$ for all $x \in X_{\mathrm{done}}(h)$,
  and let $G^{LR}$ be the position obtained when Right cuts the mark on $z$. This mark exists because $z$ is marked in $G$.
  
  \item\label{case:other-outside} \emph{The edge $e$ belongs to none of the sets in~\ref{state:disjoint}.}
  Keep $(\Gamma'_x, S'_x) \coloneqq (\Gamma_x, S_x)$ for all $x \in X_{\mathrm{done}}(h)$.
  If $e=gc_j\in\Eclground$ for a marked $c_j$ with $C_j\cap\blocked(h)=\emptyset$, then Right cuts the mark on $c_j$. Otherwise, Right cuts any remaining mark. Let $G^{LR}$ be the resulting position.
\end{proofcases}
In every case, $\edgecount{G^{LR}}=\edgecount{G}-2$.

A mark is available whenever one is required in Cases~\ref{case:other-graph} and~\ref{case:other-outside}. Indeed,
\begin{align}
|\mathcal{M}(G^L)| = |\mathcal{M}(G)|
\eqlab{A}= |E(H)| - \frac12|\mathcal{S}(G)|
= \frac12|E(H)| + \frac12(|E(H)| - |\mathcal{S}(G)|)
\eqlab{B}\ge \frac12|E(H)|
> 0,
\end{align}
where
(A) follows from $\vlow(G)=0$ by~\ref{state:position},
and (B) follows because each remaining stalk corresponds to an unclaimed variable whose variable gadget still contains an edge of the body by~\ref{state:free-stalks} and~\ref{state:free-edges}.

Let $M'_{\mathrm{var}} \coloneqq M_{\mathrm{var}}(G^{LR},h',(S'_x)_x)$ and $M'_{\mathrm{cl}} \coloneqq M_{\mathrm{cl}}(G^{LR},h')$.
Then these sets are subsets of $M_{\mathrm{var}}$ and $M_{\mathrm{cl}}$, respectively.
Restrict $\mathcal{P}_{\mathrm{var}}$ to $M'_{\mathrm{var}}$ and $\mathcal{P}_{\mathrm{cl}}$ to $M'_{\mathrm{cl}}$ to obtain $\mathcal{P}'_{\mathrm{var}}$ and $\mathcal{P}'_{\mathrm{cl}}$.

We now verify that $\mathcal{D}'$ constructed above is a defensive state.
\begin{itemize}
\item[\ref{state:position}]
The two moves remove one edge of $H$ and one mark, so $\vlow(G^{LR})=0$.

\item[\ref{state:free}] The history, the stalks, and all edges in $\Eint{x}\cup\Ecl{x}$ for $x \in \unclaimed(h)$ are unchanged, giving~\ref{state:free-stalks} and~\ref{state:free-edges}.

\item[\ref{state:cactus}]
Any vertex $z$ removed from $S_x$ in Case~\ref{case:other-graph} is unmarked in $G^{LR}$. 
The updated defensive graph $(\Gamma'_x, S'_x)$ still covers all vertices required by~\eqref{eq:d3-s}.
The vertex sets $V(\Gamma'_x)$ are unchanged from $V(\Gamma_x)$, giving~\eqref{eq:d3-v}. By~\ref{state:disjoint}, the edge $e$ belonged to at most one $E(\Gamma_x)$, and Case~\ref{case:other-graph} removes it from that set.
Thus~\eqref{eq:d3-e} holds for the new body.

\item[\ref{state:var-pair}]
If $e \in \mathcal{P}_{\mathrm{var}}(z)$ for some $z \in M_{\mathrm{var}}$, then $z$ becomes unmarked in Case~\ref{case:other-pair} and hence is absent from $M'_{\mathrm{var}}$.
Thus for every $u \in M'_{\mathrm{var}}$, both edges in $\mathcal{P}'_{\mathrm{var}}(u)$ remain in the body.

\item[\ref{state:cl-pair}]
If $e \in \mathcal{P}_{\mathrm{cl}}(z)$ for some $z\in M_{\mathrm{cl}}$, then
$z$ becomes unmarked in Case~\ref{case:other-pair} and hence $z\notin M'_{\mathrm{cl}}$. By~\ref{state:disjoint}, we have $e\notin\mathcal{P}'_{\mathrm{cl}}(c_j)$ for every $c_j\in M'_{\mathrm{cl}}$, giving~\ref{state:blocked-clause}.
 For a marked $c_j$ with $C_j\cap\blocked(h)=\emptyset$, the edge $gc_j$ belongs to no set in~\ref{state:disjoint}.
 If $e=gc_j$, then Case~\ref{case:other-outside} removes the mark on $c_j$.
 Thus~\ref{state:free-clause} still holds.

\item[\ref{state:disjoint}] The maps $\mathcal{P}'_{\mathrm{var}}$ and $\mathcal{P}'_{\mathrm{cl}}$ are restrictions of $\mathcal{P}_{\mathrm{var}}$ and $\mathcal{P}_{\mathrm{cl}}$, respectively, and $E(\Gamma'_x)\subseteq E(\Gamma_x)$ for every $x\in X_{\mathrm{done}}(h)$, so~\ref{state:disjoint} is inherited.
\end{itemize}
\end{proof}

\section*{AI disclosure}
The author obtained the proof of Theorem \ref{thm:main} during a session with GPT-6.2 Astra.
In preparing the manuscript, the author used GPT-6.2 Astra and Gemini 4 Neon for assistance with drafting, editing, and checking it.
The author reviewed and verified the final text and takes full responsibility for the content.

\bibliographystyle{plain}
\bibliography{draft}

\end{document}